\documentclass[11pt]{article}

\usepackage[margin=1in]{geometry}
\usepackage{amsmath,amssymb,amsfonts,amsthm}
\DeclareMathOperator*{\argmin}{arg\,min}

\usepackage{bm}
\usepackage{graphicx}
\usepackage{booktabs}
\usepackage{multirow}
\usepackage{array}
\usepackage{natbib} \setcitestyle{open={},close={}} 
\usepackage{hyperref} 
\usepackage{setspace}
\usepackage{enumitem}
\usepackage{soul} 
\usepackage{algorithm} 
\usepackage{algpseudocode} 
\usepackage{cleveref}
\usepackage{marvosym} 

\hypersetup{
    colorlinks=true,
    linkcolor=blue,
    citecolor=blue,
    urlcolor=blue
}

\theoremstyle{definition}

\theoremstyle{remark}

\title{A General Closed-Form Asymptotic Adaptive Step-Length Scheme for Balanced Gradient Boosting in Distributional Regression}
\author{
Qiong Wu
\thanks{Institute for Medical Biometry and Statistics, Marburg University, Hans-Meerwein Straße 6, 35043 Marburg, Germany}
\textsuperscript{\Letter}
\and
Alexandra Daub\thanks{Chair of Spatial Data Science and Statistical Learning, University of Goettingen, Platz der Göttinger Sieben 3, 37073 Göttingen, Germany} \and
Hannah Klinkhammer\footnotemark[1] \and
Andreas Mayr\footnotemark[1]
}
\date{} 

\begin{document}

\maketitle

\begingroup
\renewcommand{\thefootnote}{\Letter}
\footnotetext{Corresponding author: Qiong Wu, \texttt{rubywuqiong@gmail.com}}
\endgroup

\begin{abstract}
Gradient boosting is a popular tool for fitting distributional regression models like generalized additive models for location, scale and shape (GAMLSS). It allows variable selection and effect estimation simultaneously and works in high-dimensional settings. When multiple distribution parameters are updated by boosting, commonly used fixed step-length strategies can lead to imbalanced updates across parameters and consequently uneven regularization of the corresponding sub-models. Adopting adaptive step lengths could address this issue but existing methods either require computationally intensive numerical line searches for potential updates or depend on distribution-specific analytical derivations, which hinder practical application in a broader context. In this work, we propose a general asymptotic analytical step-length approach which provides closed-form approximations to the optimal step lengths. Our approach eliminates the need for numerical optimization while remaining applicable to arbitrary distribution parameters in GAMLSS. Extensive simulation studies demonstrate that the proposed approach achieves effect estimation, variable selection and prediction performance comparable to the benchmark line-search method at substantially lower computational cost. Applications to diffuse large B-cell lymphoma survival data and Australian health care count data further confirm its practical advantages. With our general and computationally efficient approach, it makes adaptive step-length strategy more accessible for routine use in boosting GAMLSS.
\end{abstract}


\medskip

\section{Introduction}

Generalized additive models for location, scale and shape (GAMLSS; \cite{rigby2005generalized}) provide a flexible distributional regression framework in which multiple parameters of the conditional response distribution are modelled simultaneously as additive functions of explanatory variables (\cite{ripley2004selecting}, \cite{stasinopoulos2017flexible}). This allows covariates to influence not only the location parameter (in many cases this corresponds to the mean) but also the scale and shape parameters of a distribution, thereby capturing changes in variability, skewness, and kurtosis. The framework accommodates a broad range of continuous, discrete, and mixed response distributions (\cite{stasinopoulos2008generalized}), making it suitable for diverse applications where distributional characteristics beyond the mean are of interest. Parameter-specific additive models can be defined. Each additive model can incorporate linear or nonlinear covariate effects, making GAMLSS a flexible statistical tool to model complex associations with the response distribution.

Parameter estimation in GAMLSS is commonly carried out by penalized likelihood maximization (\cite{rigby2005generalized}), which is typically effective for low- to moderate-dimensional settings, but infeasible for high-dimensional data when the number of candidate covariates exceeds the number of observations. To address this limitation, \cite{mayr2012generalized} integrated component-wise gradient boosting (\cite{buhlmann2003boosting}; \cite{hofner2014model}) into the GAMLSS framework, enabling simultaneous parameter estimation and variable selection. The original algorithm follows a cyclical updating scheme, in which every distribution parameter is updated sequentially in each boosting iteration (\cite{hofner2016gamboostlss}). Since the optimal model complexity may differ across the distribution parameters, separate stopping iterations must be determined for each parameter, resulting in a multi-dimensional tuning problem that can be computationally expensive. To overcome this computational challenge, \cite{thomas2018gradient} proposed a non-cyclical update scheme which in each boosting iteration only updates the distribution parameter yielding the largest reduction in the loss function. \cite{thomas2018gradient} showed that the non-cyclical scheme can yield similar parameter estimation and variable selection performance compared with the cyclical scheme. At the same time, this strategy requires tuning only a single global stopping iteration, thus substantially reducing the computational burden. 

However, most of the current boosting approaches employ a fixed and identical step length for every iteration, irrespective of the distribution parameter being updated. Since the negative gradients and their associated loss reductions can differ considerably across distribution parameters, updating with same step length does not necessarily represent comparable optimization progress. Consequently, the algorithm may become systematically biased towards updating the sub-models for parameters associated with larger gradients, while sub-models for parameters with smaller gradients are often not sufficiently updated. This imbalance may result in uneven regularization across sub-models, slower convergence, prolonged computation times, and ultimately suboptimal estimation of the corresponding distribution parameters. Similar phenomena have also been reported for related boosting frameworks, including distributional copula regression (\cite{hans2023boostcopula}) and multivariate GAMLSS (\cite{stromer2023boosting}).

Several approaches have recently been proposed to mitigate the imbalance caused by fixed step lengths, particularly in non-cyclical boosting. \cite{Zhang2022Adaptive} introduced the concept of shrunk optimal step length, which is determined for each candidate parameter in each iteration as the step length yielding the largest reduction in the empirical risk. By selecting the distribution parameter whose optimally scaled update achieves the greatest improvement, the algorithm enables a fairer comparison across competing sub-models and reduces the systematic bias towards parameters associated with larger gradients. Although conceptually straightforward, the practical implementation requires solving an optimization problem by numerical line search for all potential updates in every boosting iteration, which can substantially increase the computational burden. Moreover, the performance of the optimization depends on the specification of the search interval, making the procedure sensitive to user-defined tuning choices. To address these issues for Gaussian location-scale models, the authors derived (semi-)analytical expressions for the shrunk optimal step lengths, thereby avoiding repeated numerical optimization. 

Building on this work, \cite{daub2025balanced} proposed a more generally applicable adaptive step-length strategy based on the relative magnitude of the fitted base-learners. The approach balances competing candidate parameter updates by rescaling them to a comparable magnitude, thereby reducing the reliance on repeated numerical line searches and facilitating extension to response distributions beyond the Gaussian case. Nevertheless, the method requires one distribution parameter to be designated as a reference, with the step lengths for the remaining parameters derived relative to the reference. Consequently, the performance of the procedure depends on the choice of both the reference parameter and its corresponding step length. When a fixed step length is adopted for the reference parameter, the resulting updates might not be of sensible size, potentially leading to slow convergence. Alternatively, when the shrunk optimal step length is used as the reference, the method again relies on numerical optimization in every iteration. To alleviate this issue, \cite{daub2025balanced} derived approximate analytical expressions of the reference step length for selected distribution parameters of certain non-Gaussian distributions (i.e., the location parameter of the negative binomial distribution and the scale parameter of the Weibull distribution). 

Despite these advances, existing adaptive step-length approaches remain either tailored to specific distribution families or dependent on computationally demanding optimization procedures and are hence currently not broadly used in practice. Detailed review of existing adaptive step-length methods is presented in Section~\ref{sec:method}.

In this work, we address these limitations by deriving an asymptotic analytical solution to the optimization problem for adaptive step lengths as proposed by \cite{Zhang2022Adaptive} (see Section~\ref{sec:method_AA} for detailed derivation). The resulting closed-form expression is generally applicable with no restriction on distribution families or parameters. By replacing numerical line search with  an analytical expression, the proposed approach eliminates the need to specify search intervals and substantially reduces the computational burden. In contrast to the base-learner based strategy of \cite{daub2025balanced}, the proposed method does not require the selection of a reference distribution parameter or the specification of a corresponding reference step length, thereby avoiding additional manual tuning and potential bias. Consequently, the proposed approach achieves balanced updates across distribution parameters, while providing a computationally efficient and broadly applicable estimation procedure for boosting in GAMLSS. We will illustrate our approach through simulation studies (Section~\ref{sec:simulation}) and real data examples (Section~\ref{sec:real_data}) under various distributions.

\section{Methodology}
\label{sec:method}

\subsection{Boosting GAMLSS}

Suppose response $Y\in \mathbb{R}$ follows the conditional distribution
\[
Y \mid \bm{x} \sim \mathcal{D}\bigl(\theta_{1}(\bm{x}),\ldots,\theta_{K}(\bm{x})\bigr),
\]
where $\bm{x} = (x_{1}, \dots, x_{J})^\top \in \mathbb{R}^J$ are $J$ covariates, $\mathcal{D}$ denotes a parametric distribution characterized by $K$ distribution parameters $\theta_k: \mathbb{R}^J\to \mathbb{R}, k=1,\dots, K$. Generalized additive models for location, scale and shape (GAMLSS, \cite{rigby2005generalized}) model each parameter $\theta_k$ by an additive predictor $\eta_{\theta_k}: \mathbb{R}^J\to \mathbb{R}$ based on $J$ covariates through a monotone link function $g_k$
\[
g_k(\theta_{k}(\bm{x}))=\eta_{\theta_k}(\bm{x}) = \beta_{0,k}+\sum_{j=1}^{J}f_{j,k}(x_{j}), \ k=1, \dots, K,
\]
which is often referred as the sub-model for distribution parameter $\theta_k$. $\beta_{0,k}$ is the intercept of the sub-model and $f_{j,k}: \mathbb{R}\to \mathbb{R}$ representing the effect of covariate $x_j$ included in the predictor $\eta_{\theta_k}$ which can be various types of effects (e.g. linear, smooth, random and spatial).

Given a set of observations $(\bm{x}_i, y_i)$ with $\bm{x}_i = (x_{i1}, \dots, x_{iJ})^\top, \, i=1,\ldots,n$, the estimation of a GAMLSS model is often performed by minimizing the empirical risk $\sum_{i=1}^{n}
\rho(y_i,\boldsymbol{\eta}_i)$, where $\boldsymbol{\eta}_i = (\eta_{\theta_1}(\bm{x}_i), \dots, \eta_{\theta_K}(\bm{x}_i))^\top$ and the loss function $\rho(y,\boldsymbol{\eta})$ is usually defined as the negative log-likelihood which measures the discrepancy between realization $y$ and the model based on $\boldsymbol{\eta}=(\eta_{\theta_1}, \dots, \eta_{\theta_K})^\top$. Solving this optimization problem directly is typically effective and feasible for low- and moderate-dimensional data scenarios, but less suitable for high-dimensional data where the number of covariates exceeds the number of observations $(J > n)$.

One approach to allow estimation of GAMLSS in high-dimensional settings is to adopt component-wise gradient boosting (\cite{mayr2012generalized}). It considers a cyclical scheme for updating $K$ sub-models; that is the predictor for every distribution parameter is updated sequentially within each boosting iteration. When updating predictor $\eta_{\theta_k}$ in iteration $m$, the residual $r_{\theta_k}(y, \boldsymbol{\eta})$ given by the negative gradient of the loss function $\rho(y,\boldsymbol{\eta})$ with respect to predictor $\eta_{\theta_k}$ is derived and evaluated at the current predictors, i.e.
\[
r_{\theta_k, i}^{[m]} = \left.
-\frac{\partial \rho(y,\boldsymbol{\eta})}
{\partial \eta_{\theta_k}}
\right|_{\boldsymbol{\eta}=\left(\hat\eta_{\theta_1}^{[m]}(\bm{x}_i), \dots, \hat\eta_{\theta_{k-1}}^{[m]}(\bm{x}_i), \hat\eta_{\theta_k}^{[m-1]}(\bm{x}_i), \dots, \hat\eta_{\theta_K}^{[m-1]}(\bm{x}_i)\right)^\top,\ y=y_i}.
\]

The algorithm then considers a set of base-learner functions of covariates \{$h_{j,\theta_k}, j=1,\dots, J$\} to fit the residual. Each base-learner $h_{j,\theta_k}$ can be a linear or nonlinear model such as a smoothing spline with a low degree of freedom on covariate $x_j$. The base-learner providing the best fit (denoted as $\hat{h}_{j^\ast, \theta_k}$) is selected (\cite{buhlmann2003boosting}). The predictor is then updated by adding a shrunk version of the best-fitting base-learner, i.e.
\[
\hat{\eta}_{\theta_k}^{[m]}(\bm{x}_i)=\hat{\eta}_{\theta_k}^{[m-1]}(\bm{x}_i)+\nu \hat{h}_{j^\ast, \theta_k}(x_{ij^\ast}),
\]
where $\nu$ denotes the step length and is typically set to be $0.1$ (\cite{hofner2014model,hofner2016gamboostlss}). The procedure then updates the predictor of next parameter in a similar fashion until all predictors have been updated and the algorithm moves on to the next boosting iteration. Repeating this update procedure yields ensemble models whose complexity are controlled through early stopping after a predefined number of boosting iterations. Resampling methods such as cross-validation can be used to determine the optimal stopping iteration for each sub-model (denoted as $m_{\mathrm{stop}, k}$ for $\theta_k$), where the loss function serves as the measure of prediction error. In this way, the early stopping mechanism can facilitate the prevention of overfitting and yield shrinkage in the estimated covariate effects as well as an intrinsic variable selection (\cite{buhlmann2007boosting}). 

When boosting GAMLSS with the above cyclical scheme, separate stopping iterations must be determined for each parameter, resulting in a multi-dimensional tuning problem (typically by grid search) that can be computationally expensive.  \cite{thomas2018gradient} proposed a non-cyclical alternative in which all candidate updates across the distribution parameters are evaluated simultaneously and only the update yielding the largest reduction in the empirical risk is performed. This modification replaces the multiple stopping iterations required by cyclical boosting with a single global stopping iteration ($m_{\mathrm{stop}}$), thereby considerably simplifying model tuning. They also managed to show that the non-cyclical scheme can yield comparable performance in terms of estimation and variable selection when compared with the cyclical scheme. The complete non-cyclical boosting algorithm for GAMLSS is displayed in Algorithm~\ref{alg:noncyclic}.

Regarding the step length in line 7 of Algorithm~\ref{alg:noncyclic}, the standard boosting algorithm employs an identical fixed step length for all base-learners and distribution parameters in all boosting iterations, i.e. $\nu_{j\ast,\theta_k}^{[m]} = \nu$. A common choice of the fixed step length is $\nu=0.1$, because \cite{buhlmann2007boosting} argued that a small fixed step length has similar predictive accuracy as using adaptive step length obtained from line search. However, their argument was derived on models with a single predictor. For models with multiple predictors such as GAMLSS, a single step length of $\nu = 0.1$ for all $K$ parameters may be too small for one parameter but too big for another due to different scales of contribution to the loss reduction. This problem is more prominent for non-cyclical boosting where the algorithm does not provide equal opportunity for updates across parameters intrinsically. As a consequence it can lead to imbalanced updates where one distribution parameter is updated more frequently while another one is barely touched. This phenomenon has been illustrated in \cite{Zhang2022Adaptive} for a Gaussian location-scale model. This limitation can be addressed by a data-driven choice of adaptive step length for different distribution parameters. Next, we will review the existing methods of determining adaptive step lengths (\cite{Zhang2022Adaptive}, \cite{daub2025balanced}) and propose our new method afterwards which provides a more widely-applicable and easier-to-implement solution. An overview of the relationship among these methods together with their corresponding abbreviations is provided in Figure~\ref{fig:overview_sl}, serving as a road map to show how the different methods fit into the overall framework.

\begin{algorithm}[H]
\caption{Non-cyclical boosting for GAMLSS}
\label{alg:noncyclic}
\begin{algorithmic}[1]

\State Initialize the predictors
$\hat{\eta}^{[0]}_{\theta_1},\ldots,\hat{\eta}^{[0]}_{\theta_K}$
with offset values.

\For{boosting iteration $m=1,\ldots,m_{\mathrm{stop}}$}

    \For{$k=1,\ldots,K$}

        \State Compute the estimated negative gradient vector
        $\bm{r}^{[m]}_{\theta_k} = (r^{[m]}_{\theta_k, 1}, \dots, r^{[m]}_{\theta_k, n})^\top$.

        \State Fit every base-learner to the negative gradient vector:
        \[
        \bm{r}^{[m]}_{\theta_k}
        \rightarrow
        \hat{\bm{h}}^{[m]}_{j,\theta_k}=(\hat{h}^{[m]}_{j,\theta_k}(x_{1j}), \dots, \hat{h}^{[m]}_{j,\theta_k}(x_{nj}))^\top,
        \qquad j=1,\ldots,J.
        \]

        \State Select the best-fitting base-learner
        $\hat{\bm{h}}^{[m]}_{j^\ast,\theta_k}$, where
        \[
        j^\ast
        =
        \argmin_{j\in\{1,\ldots,J\}}
        \sum_{i=1}^n
        \left(
        r^{[m]}_{\theta_k,i}
        -
        \hat{h}^{[m]}_{j,\theta_k}(x_{ij})
        \right)^2.
        \]

        \State Choose the step length
        $\nu^{[m]}_{j\ast,\theta_k}$ (e.g., $\nu^{[m]}_{j\ast,\theta_k}=0.1$).

        \State Compute the potential update
        \[
        \hat{\eta}^{[m-1]}_{\theta_k}(\bm{x}_i)
        +
        \nu^{[m]}_{j\ast,\theta_k}
        \hat{h}^{[m]}_{j^\ast,\theta_k}(x_{ij^\ast}),\ i=1, \dots, n
        \]
        \State and the corresponding loss function
        \[
        \rho_k^{[m]}
        =
        \sum_{i=1}^n
        \rho
        \left(
        y_i,
        \hat{\eta}_{\theta_1}^{[m-1]}(\bm{x}_{i}),
        \ldots,
        \hat{\eta}_{\theta_k}^{[m-1]}(\bm{x}_{i})
        +
        \nu_{j\ast,\theta_k}^{[m]}
        \hat{h}_{j^\ast,\theta_k}^{[m]}(x_{ij^\ast}),
        \ldots,
        \hat{\eta}_{\theta_K}^{[m-1]}(\bm{x}_{i})
        \right).
        \]

    \EndFor

    \State Determine the predictor to update
    \[
    k^\ast
    =
    \argmin_{k\in\{1,\ldots,K\}}
    \rho_k^{[m]}.
    \]

    \State Update the selected predictor, for $i=1,\dots, n$,
    \[
    \hat{\eta}^{[m]}_{\theta_k}(\bm{x}_{i})
    =
    \begin{cases}
    \hat{\eta}^{[m-1]}_{\theta_k}(\bm{x}_{i})
    +
    \nu^{[m]}_{j\ast,\theta_k}
    \hat{h}^{[m]}_{j^\ast,\theta_k}(x_{ij^\ast})
    & \text{if }k=k^\ast,\\[0.4em]
    \hat{\eta}^{[m-1]}_{\theta_k}(\bm{x}_{i})
    & \text{if }k\neq k^\ast.
    \end{cases}
    \]

\EndFor

\end{algorithmic}
\end{algorithm}

\subsection{Shrunk optimal step length}
\label{sec:shrunk_optimal_asl}

\cite{Zhang2022Adaptive} proposed the shrunk optimal step-length strategy in which the step length is determined individually for each distribution parameter in each boosting iteration. Specifically, the step length $\nu_{j\ast, \theta_k}^{[m]}$ in line 7 of Algorithm~\ref{alg:noncyclic} is specified as

\begin{equation}
\label{eqn:LS}
    \nu_{j\ast,\theta_k}^{[m]} = \lambda \cdot \nu_{j\ast,\theta_k}^{\ast[m]} \quad \text{with} \quad \nu_{j\ast,\theta_k}^{\ast[m]} = \arg\min_{\nu} \sum_{i=1}^{n}
\rho\!\left( y_i, \hat{\eta}^{[m-1]}_{\theta_k}(\bm{x}_{i})+\nu\cdot\hat{h}^{[m]}_{j^\ast,\theta_k}(x_{ij^\ast}) \right),
\end{equation}
where $\lambda$ is a shrinkage factor to ensure that updates are performed in sufficiently small steps to avoid overfitting (usually $\lambda =  0.1$).  For notation ease predictors not for $\theta_k$ are omitted from the loss function in \Cref{eqn:LS}. \Cref{eqn:LS} tells that the optimal step length $\nu_{j\ast,\theta_k}^{\ast[m]}$ is chosen as the one that minimizes the loss function along the selected update direction, thus adapts the update magnitude. Consequently, candidate updates corresponding to different distribution parameters become directly comparable, leading to a more balanced selection of sub-models throughout the boosting process.

The one-dimensional optimization problem of \Cref{eqn:LS} could be solved in general by a line search for each selected base-learner and distribution parameter. However, this would be computationally demanding. In addition, specification of an appropriate search interval for each parameter is challenging.

For Gaussian location-scale models, \cite{Zhang2022Adaptive} were able to derive (semi-)analytical formulas for the optimal step lengths when linear base-learners are considered. Specifically, consider a Gaussian location-scale model
$$Y_i \sim \mathcal{N}(\mu_i,\sigma_i^2), \qquad i=1,\ldots,n,\\$$
$$\mu_i = \eta_{\mu_i}, \qquad \log(\sigma_i)=\eta_{\sigma_i}.$$
When linear base-learners are considered, the authors showed that when updating the location parameter $\mu$, the exact analytical solution for $\nu_{j^\ast,\mu}^{*[m]}$ is given as
\begin{equation}
\nu_{j^\ast,\mu}^{*[m]}
=
\frac{
\displaystyle\sum_{i=1}^{n} (\hat{h}_{j^\ast,\mu}^{[m]}(x_{ij^*}))^2
}{
\displaystyle\sum_{i=1}^{n} \frac{ (\hat{h}_{j^\ast,\mu}^{[m]}(x_{ij^*}))^2 }{ (\hat\sigma_i^{[m-1]})^2 }
}. \label{eqn:gaussian_aasl_mu_v2}
\end{equation}
No exact analytical solution can be derived for $\nu_{j^\ast,\sigma}^{*[m]}$, but the authors showed heuristically that the optimal step length for updating $\sigma$ approaches approximately 0.5 as number of boosting iterations increases, i.e.
\begin{equation}
\label{eqn:gaussian_sigma_0.5}
\lim_{m\to\infty}\nu_{j^*,\sigma}^{*[m]}\approx\frac{1}{2}.
\end{equation}
Simulation studies showed that such analytical approximation performs well in terms of estimation and variable selection with substantial relief in computational burden comparing with line search. However, no closed-form solution was provided for other types of base-learners for Gaussian or when non-Gaussian distributions are considered, leaving line search the only option for general GAMLSS. 

\subsection{Base-learner based step length}

To avoid the repeated numerical optimization required by the shrunk optimal step-length approach, \cite{daub2025balanced} proposed an alternative adaptive step-length strategy based on the relative magnitude of the fitted base-learners. The method rescales the step lengths such that competing updates of different distribution parameters become comparable with respect to the size of their fitted base-learners. Specifically, the step length of parameter $\theta_k$ can be derived based on the step length of a reference parameter $\theta_r$ through the following relationship

\begin{equation}
\label{eqn:bl_relationship}
\nu_{j\ast,\theta_k}^{[m]}
=
\nu_{j\ast,\theta_r}^{[m]}
\frac{
\left\|
\hat{\bm{h}}_{j^*,\theta_r}^{[m]}
\right\|_2^2
}{
\left\|
\hat{\bm{h}}_{j^*,\theta_k}^{[m]}
\right\|_2^2
},
\end{equation}
where $\left\|\hat{\bm{h}}_{j^*,\theta_k}^{[m]}\right\|_2^2$ denotes the squared Euclidean norm of the best-fitting base-learner for $\theta_k$ in the iteration $m$. Consequently, the candidate updates of different parameters are rescaled to a comparable magnitude before evaluating their reduction in empirical risk.

Compared with the shrunk optimal step length, this strategy substantially reduces the need for repeated numerical line searches and can be applied to a broader class of response distributions. Nevertheless, its practical implementation still requires two design choices: the selection of an appropriate reference parameter and the specification of the corresponding reference step length. These choices directly determine the resulting step lengths for all remaining distribution parameters.

Several options on these choices were discussed in \cite{daub2025balanced}. When a fixed step length (e.g. 0.1) is adopted for the reference parameter, although the base-learner relationship in \Cref{eqn:bl_relationship} achieves the relative balance across parameters, the resulting updates may no longer be of reasonable sizes, potentially leading to slow convergence and long computation time. Alternatively, the reference step length can itself be determined adaptively using the shrunk optimal step-length strategy. In this case, however, the method inherits the same computational challenges as discussed in Section~\ref{sec:shrunk_optimal_asl}. For selected parameters in specific non-Gaussian models \cite{daub2025balanced} derived approximate analytical solutions as another option of the reference step lengths, including the location parameter in a negative binomial location-scale model as well as the scale parameter in a Weibull scale-shape model. These approximations, however, depend on the optimal step length used in the most recent update of the corresponding distribution parameter with the same best-fitting covariate. Consequently, their implementation requires additional bookkeeping throughout the boosting process which could make it difficult to apply especially when certain screening steps (e.g. batch-building procedure) are also considered before iterative boosting when handling data with huge number of covariates (\cite{wu2026pnas}). No general rules for derivation were given, making it still specific to parameters of certain response distributions.

These observations suggest that an ideal adaptive step-length strategy should avoid numerical optimization to the largest extent to achieve computational efficiency, admit a simple analytical solution that is straightforward to implement, and be applicable to all parameters across a broad range of response distributions. Our methodology proposed in Section~\ref{sec:method_AA} is exactly developed with these objectives in mind.

\subsection{Asymptotic analytical step length}
\label{sec:method_AA}
In this section, we introduce the proposed asymptotic analytical step-length strategy for boosting GAMLSS. We begin by deriving a general version that is applicable to arbitrary distribution parameters. The proposed strategy is subsequently illustrated for three representative response distributions: the Gaussian distribution for continuous responses, the accelerated failure time (AFT) Weibull distribution for survival outcomes and the negative binomial distribution for count data. Together, these examples cover three major classes of response variables commonly encountered in practice and demonstrate the broad applicability of the proposed framework. Although the presentation focuses on these distributions, the proposed derivation readily extends to any other GAMLSS response distribution.

\subsubsection{General derivation}
For a general derivation of step length $\nu_{j^\ast,\theta_k}^{[m]}$ in line 7 of Algorithm~\ref{alg:noncyclic}, we start with the optimization problem in \Cref{eqn:LS}. The first-order condition is
$$
\frac{\partial}{\partial \nu}
\sum_{i=1}^{n}
\rho\!\left( y_i, \hat{\eta}^{[m-1]}_{\theta_k}(\bm{x}_{i})+\nu\cdot\hat{h}^{[m]}_{j^\ast,\theta_k}(x_{ij^\ast}) \right)
=0.
$$
The chain rule yields
\begin{equation}
\label{eqn:foc}
-\sum_{i=1}^{n}
r_{\theta_k}\!\left(
y_i, \hat{\eta}^{[m-1]}_{\theta_k}(\bm{x}_{i})+\nu\cdot\hat{h}^{[m]}_{j^\ast,\theta_k}(x_{ij^\ast}) \right)
\hat{h}^{[m]}_{j^\ast,\theta_k}(x_{ij^\ast})
=0,
\end{equation}
where as mentioned previously $r_{\theta_k}(y, \boldsymbol{\eta}) = -\frac{\partial \rho(y,\boldsymbol{\eta})}
{\partial \eta_{\theta_k}}$ denotes the residual on $\theta_k$ and again predictors not for distribution parameter $\theta_k$ are omitted for notation simplicity.

When $m$ becomes large, it is expected that $\hat{h}^{[m]}_{j^\ast,\theta_k}(x_{ij^\ast})$ becomes small, thus with a bounded step length $\nu$, $\nu\cdot\hat{h}^{[m]}_{j^\ast,\theta_k}(x_{ij^\ast})$ is expected to be small as well. For small $\nu\cdot\hat{h}^{[m]}_{j^\ast,\theta_k}(x_{ij^\ast})$, a first-order Taylor approximation around $\hat{\eta}^{[m-1]}_{\theta_k}(\bm{x}_{i})$ gives
\begin{align}
&\quad r_{\theta_k}\!\left(
y_i, \hat{\eta}^{[m-1]}_{\theta_k}(\bm{x}_{i})+\nu\cdot\hat{h}^{[m]}_{j^\ast,\theta_k}(x_{ij^\ast})
\right) \nonumber \\
&\approx
r_{\theta_k}\!\left( y_i, \hat{\eta}^{[m-1]}_{\theta_k}(\bm{x}_{i}) \right)
+ \left. \frac{\partial r_{\theta_k}(y, \boldsymbol{\eta})}{\partial \eta_{\theta_k}} \right|_{
\boldsymbol{\eta} = \hat{\boldsymbol{\eta}}^{[m-1]}_i}
\nu\cdot\hat{h}^{[m]}_{j^\ast,\theta_k}(x_{ij^\ast}) \nonumber \\
& = r_{\theta_k, i}^{[m-1]} + \left. \frac{\partial r_{\theta_k}(y, \boldsymbol{\eta})}{\partial \eta_{\theta_k}} \right|_{
\boldsymbol{\eta} = \hat{\boldsymbol{\eta}}^{[m-1]}_i}
\nu\cdot\hat{h}^{[m]}_{j^\ast,\theta_k}(x_{ij^\ast}). \label{eqn:taylor_appox}
\end{align}

We denote $r_{\theta_k}\!\left( y_i, \hat{\eta}^{[m-1]}_{\theta_k}(\bm{x}_{i}) \right) = r_{\theta_k}\!\left( y_i, \hat{\boldsymbol{\eta}}^{[m-1]}_i \right)$ as $r_{\theta_k, i}^{[m-1]}$ for simplicity and substitute the first-order Taylor approximation (\Cref{eqn:taylor_appox}) into the first-order condition (\Cref{eqn:foc}) and obtain
\begin{align*}
\sum_{i=1}^{n}
\left[
r_{\theta_k, i}^{[m-1]} \hat{h}^{[m]}_{j^\ast,\theta_k}(x_{ij^\ast})
+ \nu\cdot(\hat{h}^{[m]}_{j^\ast,\theta_k}(x_{ij^\ast}))^2
\left. \frac{\partial r_{\theta_k}(y, \boldsymbol{\eta})}{\partial \eta_{\theta_k}} \right|_{
\boldsymbol{\eta} = \hat{\boldsymbol{\eta}}^{[m-1]}_i}
\right]
=0.
\end{align*}

Hence, the asymptotic approximation to the optimal solution of \Cref{eqn:LS} is
\begin{align}
\label{eqn:aasl_general}
\nu^{*[m]}_{j^\ast,\theta_k}
= -\frac{ \displaystyle\sum_{i=1}^{n} r_{\theta_k, i}^{[m-1]} \hat{h}^{[m]}_{j^\ast,\theta_k}(x_{ij^\ast}) }{ 
\displaystyle\sum_{i=1}^{n} (\hat{h}^{[m]}_{j^\ast,\theta_k}(x_{ij^\ast}))^2
\left. \frac{\partial r_{\theta_k}(y, \boldsymbol{\eta})}{\partial \eta_{\theta_k}} \right|_{
\boldsymbol{\eta} = \hat{\boldsymbol{\eta}}^{[m-1]}_i}
}.
\end{align}

Further shrinkage is applied to obtain the asymptotic analytical step length (AASL) for the boosting update
\begin{align}
\label{eqn:aasl_boosting}
\nu_{j\ast,\theta_k}^{[m]} = \lambda\nu^{*[m]}_{j^\ast,\theta_k},
\end{align}
where $\lambda$ is the shrinkage factor and typically $\lambda=0.1$.

The proposed asymptotic analytical step length provides a closed-form analytical approximation to the shrunk optimal step length for arbitrary distribution parameters within the GAMLSS framework. Applying the proposed approach to a specific response distribution requires only the additional efforts on calculating the first derivative of the corresponding residual function with respect to the additive predictor. Compared with solving the optimization problem in \Cref{eqn:LS} for a specific distribution from the beginning, this represents a considerably simpler task and facilitates the extension to a wide range of response distributions.

\subsubsection{AASL for Gaussian distribution}
\label{sec:AA_gaussian}

For a Gaussian location-scale model, suppose we have
\begin{align*}
Y_i &\sim \mathcal{N}(\mu_i,\sigma_i^2), \quad i=1,\ldots,n,\\
\mu_i &= \eta_{\mu_i}, \quad
\log(\sigma_i)=\eta_{\sigma_i},
\end{align*}
where $\eta_{\mu_i}$ and $\eta_{\sigma_i}$ denote the additive predictors for $\mu_i$ and $\sigma_i$ respectively. Given observation $(\bm{x}_i, y_i)$, the loss is
\begin{align*}
\rho(y_i,\boldsymbol{\eta}_i)
=
-\ell(\mu_i, \sigma_i | \bm{x}_i, y_i)
\propto
\log(\sigma_i) + \frac{(y_i-\mu_i)^2}{2\sigma_i^2}
= \eta_{\sigma_i} + \frac{ (y_i-\eta_{\mu_i})^2 }{ 2\exp(2\eta_{\sigma_i}) },
\end{align*}
where $\boldsymbol{\eta}_i = (\eta_{\mu_i}, \eta_{\sigma_i})^\top$. The residuals are calculated as negative gradients of loss function
\begin{align*}
r_{\mu_i}
&=
-\frac{ \partial \rho(y_i,\boldsymbol{\eta}_i) }{ \partial \eta_{\mu_i} }
= \frac{ y_i-\eta_{\mu_i} }{ \exp(2\eta_{\sigma_i}) }, 
\\
r_{\sigma_i}
&=
-\frac{ \partial \rho(y_i,\boldsymbol{\eta}_i) }{ \partial \eta_{\sigma_i} }
= \frac{ (y_i-\eta_{\mu_i})^2 }{ \exp(2\eta_{\sigma_i}) } - 1. 
\end{align*}
We further derive the first derivative of the residual functions with respect to the corresponding additive predictor
\begin{align*}
\frac{\partial r_{\mu_i}}{\partial \eta_{\mu_i}} &=
 - \frac{1}{\exp\!\left(2\eta_{\sigma_i}\right)}, \\
 \frac{\partial r_{\sigma_i}}{\partial \eta_{\sigma_i}} &=
- 2\frac{(y_i-\eta_{\mu_i})^2}{\exp(2\eta_{\sigma_i})} = -2(r_{\sigma_i} + 1).
\end{align*}
According to \Cref{eqn:aasl_general}, the asymptotic optimal solutions for $\mu$ and $\sigma$ can be obtained as
\begin{align}
\label{eqn:gaussian_aasl_mu_v1}
\nu_{j^\ast,\mu}^{*[m]}
&=
-\frac{
\displaystyle\sum_{i=1}^{n} r_{\mu_i}^{[m-1]} \hat{h}^{[m]}_{j^\ast,\mu}(x_{ij^\ast})
}{
\displaystyle\sum_{i=1}^{n} (\hat{h}^{[m]}_{j^\ast,\mu}(x_{ij^\ast}))^2
\cdot
\left. \frac{\partial r_{\mu_i}}{\partial \eta_{\mu_i}} \right|_{\eta_{\mu_i}=\hat\eta_{\mu_i}^{[m-1]}, \eta_{\sigma_i}=\hat\eta_{\sigma_i}^{[m-1]}}
}  \nonumber \\
&=
\frac{
\displaystyle\sum_{i=1}^{n} r_{\mu_i}^{[m-1]} \hat{h}^{[m]}_{j^\ast,\mu}(x_{ij^\ast})
}{
\displaystyle\sum_{i=1}^{n} (\hat{h}^{[m]}_{j^\ast,\mu}(x_{ij^*}))^2
\cdot
\dfrac{1}{\exp\!\left(2\hat\eta_{\sigma_i}^{[m-1]}\right)}
},
\end{align}

\begin{align}
\nu_{j^\ast,\sigma}^{*[m]}
&=-
\frac{
\displaystyle
\sum_{i=1}^{n}
r_{\sigma_i}^{[m-1]}
\hat h^{[m]}_{j^\ast,\sigma}(x_{ij^\ast})
}{
\displaystyle
\sum_{i=1}^{n}
(\hat h^{[m]}_{j^\ast,\sigma}(x_{ij^\ast}))^2
\cdot
\left.
\frac{\partial r_{\sigma_i}}
{\partial \eta_{\sigma_i}}
\right|_{\eta_{\mu_i}=\hat\eta_{\mu_i}^{[m-1]}, \eta_{\sigma_i}=\hat\eta_{\sigma_i}^{[m-1]}}
} \nonumber \\
&=
\frac{
\displaystyle\sum_{i=1}^{n} r_{\sigma_i}^{[m-1]} \hat{h}^{[m]}_{j^\ast,\sigma}(x_{ij^\ast})
}{
\displaystyle 2\sum_{i=1}^{n} (\hat{h}^{[m]}_{j^\ast,\sigma}(x_{ij^\ast}))^2 (r_{\sigma_i}^{[m-1]} + 1)
}. \label{eqn:gaussian_aasl_sigma}
\end{align}

They are further multiplied by a shrinkage factor to obtain the respective AASL. To establish the connection with the existing literature, we show in Appendix~A.2 that the AASL for $\mu$ coincides with the exact analytical formula of shrunk optimal step length in \cite{Zhang2022Adaptive} when unpenalized linear base-learners are concerned. Such consistency is expected, because the negative gradient on $\mu$ of Gaussian distribution is linear in $\eta_{\mu}$, same as the first-order Taylor expansion.  We also show that the AASL for $\sigma$ has the same approximate limit of 0.05 reported by \cite{Zhang2022Adaptive}. When base-learners other than unpenalized linear ones are considered, there is no analytical formula by \cite{Zhang2022Adaptive} for Gaussian location-scale model, while our approach is readily applicable for other types of base-learners.
 
\subsubsection{AASL for AFT-Weibull and negative binomial models}

When we work with survival data, the response variables are often denoted as 
\[
\{\tilde{T}_i,\delta_i\}, \qquad i=1,\dots,n,
\]
where $\tilde{T}_i=\min\{T_i, C_i\}$ is the observed survival time with $T_i$ being the underlying survival time and $C_i$ being the censoring time, and $\delta_i=I(T_i \leq C_i)$ is the event indicator.

We assume the following AFT-Weibull model for the underlying survival time
\begin{align*}
\label{eqn:aft_weibull}
\log(T_i) = \mu_i + \sigma_i\varepsilon_i,
\end{align*}
where
\[
\varepsilon_i \sim \text{standard Gumbel (minimum)}
\]
with
$f_\varepsilon(\varepsilon_i) = \exp\!\left(\varepsilon_i-\exp(\varepsilon_i)\right)$ and $S_\varepsilon(\varepsilon_i) = \exp\!\left(-\exp(\varepsilon_i)\right)$.

Consider a distributional regression approach for the above AFT-Weibull model:
\[
\mu_i = \eta_{\mu_i} \text{ and } \log(\sigma_i) = \eta_{\sigma_i},
\]
where $\eta_{\mu_i}$ and $\eta_{\sigma_i}$ denote the additive predictors for $\mu_i$ and $\sigma_i$ respectively. We further assume independent censoring, resulting in a loss function of
\begin{align*}
\rho(y_i,\delta_i,\boldsymbol{\eta}_i)
&= -\log\left[\left(\frac{1}{\sigma_i}f_{\varepsilon}\left(\frac{y_i-\mu_i}{\sigma_i}\right)\right)^{\delta_i}\cdot\left(S_{\varepsilon}\left(\frac{y_i-\mu_i}{\sigma_i}\right)\right)^{1-\delta_i}\right] \\
&= \delta_i\eta_{\sigma_i} - \delta_i\left( \frac{y_i-\eta_{\mu_i}}{\exp(\eta_{\sigma_i})} \right)
+ \exp\!\left( \frac{y_i-\eta_{\mu_i}}{\exp(\eta_{\sigma_i})} \right),
\end{align*}
where $y_i = \log(\tilde{T}_i)$ and $\boldsymbol{\eta}_i = (\eta_{\mu_i}, \eta_{\sigma_i})^\top$.

Applying \Cref{eqn:aasl_general} gives us the following asymptotic optimal solutions for $\mu$ and $\sigma$
\begin{align}
\nu_{j^\ast,\mu}^{*[m]}
&= 
\frac{
\displaystyle
\sum_{i=1}^{n}
r_{\mu_i}^{[m-1]}
\hat h^{[m]}_{j^\ast,\mu}(x_{ij^\ast})
}{
\displaystyle
\sum_{i=1}^{n}
(\hat h^{[m]}_{j^\ast,\mu}(x_{ij^\ast}))^2
\exp(-2\hat\eta_{\sigma_i}^{[m-1]})\exp\left(\frac{y_i-\hat\eta_{\mu_i}^{[m-1]}}{\exp(\hat\eta_{\sigma_i}^{[m-1]})}\right)
}, 
\end{align}
\begin{align}
 \nu_{j^\ast,\sigma}^{*[m]}
&= 
\frac{
\displaystyle
\sum_{i=1}^{n}
r_{\sigma_i}^{[m-1]}
\hat h^{[m]}_{j^\ast,\sigma}(x_{ij^\ast})
}{
\displaystyle
\sum_{i=1}^{n}
(\hat h^{[m]}_{j^\ast,\sigma}(x_{ij^\ast}))^2
\left[ r_{\sigma_i}^{[m-1]} + \delta_i + (y_i-\hat\eta_{\mu_i}^{[m-1]})^2 \exp(-2\hat\eta_{\sigma_i}^{[m-1]})\exp\left(\frac{y_i-\hat\eta_{\mu_i}^{[m-1]}}{\exp(\hat\eta_{\sigma_i}^{[m-1]})}\right) \right]
}.   
\end{align}
They are further multiplied by a shrinkage factor to obtain the respective AASL. Detailed derivations are shown in Appendix A.3. Note that \cite{daub2025balanced} modelled the underlying survival time ($T_i$) using Weibull distribution without considering censoring. But in practice, it is more likely that the actual survival time of some individual observations cannot be observed due to censoring. Therefore, we are using AFT-Weibull to model the observed survival time ($\tilde{T}_i$) which also takes censoring into consideration.  

To model count data under the GAMLSS framework, we consider negative binomial as response distribution. Suppose we have
\[
Y_i \sim  \mathcal{NB}(\mu_i, \alpha_i), \ i=1,\dots, n
\]
with
\[
\mathbb{E}[Y_i] = \mu_i,
\qquad
\operatorname{Var}(Y_i) = \mu_i + \alpha_i\mu_i^2.
\]
This parameterization follows \cite{hilbe2011negative} and is implemented as \texttt{NBI} in the \texttt{gamlss} package in R (\cite{stasinopoulos2022gamlss}). Following common practice, log link functions are used for both the location parameter $\mu$ and the dispersion parameter $\alpha$, that is
\[
\log(\mu_i)=\eta_{\mu_i},
\qquad
\log(\alpha_i)=\eta_{\alpha_i},
\]
where $\eta_{\mu_i}$ and $\eta_{\alpha_i}$ denote the additive predictors for $\mu_i$ and $\alpha_i$ respectively. According to \Cref{eqn:aasl_general}, the asymptotic optimal solution for $\mu$ can be obtained as 
\begin{align}
\label{eqn:nb_aasl_mu}
\nu_{j^\ast,\mu}^{*[m]}
= \frac{
\displaystyle
\sum_{i=1}^{n}
r_{\mu_i}^{[m-1]}
\hat h^{[m]}_{j^\ast,\mu}(x_{ij^\ast})
}{
\displaystyle\sum_{i=1}^{n}
(\hat h^{[m]}_{j^\ast,\mu}(x_{ij^*}))^{\,2}
\left( \exp(-\hat\eta_{\alpha_i}^{[m-1]})+y_i \right) \hat{p}_i^{[m-1]} (1-\hat{p}_i^{[m-1]})
},
\end{align}
where $\hat{p}_i^{[m-1]}$ is defined as 
\begin{align}
\label{eqn:nb_prob}
\hat{p}_i^{[m-1]} = \frac{ \exp(-\hat\eta_{\alpha_i}^{[m-1]}) }{ \exp(\hat\eta_{\mu_i}^{[m-1]})+\exp(-\hat\eta_{\alpha_i}^{[m-1]})} .
\end{align}
Similarly, we can derive the asymptotic optimal solution for $\alpha$ as
\begin{align}
\label{eqn:nb_aasl_alpha}
\nu_{j^\ast,\alpha}^{*[m]}
= -\frac{
\displaystyle
\sum_{i=1}^{n}
r_{\alpha_i}^{[m-1]}
\hat h^{[m]}_{j^\ast,\alpha}(x_{ij^\ast})
}{
\displaystyle
\sum_{i=1}^{n}
(\hat h^{[m]}_{j^\ast,\alpha}(x_{ij^\ast}))^2
\cdot
\left.
\frac{\partial r_{\alpha_i}}
{\partial \eta_{\alpha_i}}
\right|_{\eta_{\mu_i}=\hat\eta_{\mu_i}^{[m-1]}, \eta_{\alpha_i}=\hat\eta_{\alpha_i}^{[m-1]}}
},
\end{align}
with
\begin{align}
\label{eqn:nb_alpha_2nd_derivative}
\left.\frac{\partial r_{\alpha_i}}{\partial \eta_{\alpha_i}}\right|_{\eta_{\mu_i}=\hat\eta_{\mu_i}^{[m-1]}, \eta_{\alpha_i}=\hat\eta_{\alpha_i}^{[m-1]}}
&=
-r_{\alpha_i}^{[m-1]} + \exp(-2\hat\eta_{\alpha_i}^{[m-1]})\left[
\psi_1\!\left(y_i+\exp(-\hat\eta_{\alpha_i}^{[m-1]})\right) - \psi_1\!\left(\exp(-\hat\eta_{\alpha_i}^{[m-1]})\right)
\right] \nonumber \\
&\quad + \exp(-\hat\eta_{\alpha_i}^{[m-1]}) (1-\hat{p}_i^{[m-1]})^2
+ y_i (\hat{p}_i^{[m-1]})^2,    
\end{align}
where $\psi_1(\cdot)$ denotes the tri-gamma function and $\hat{p}_i^{[m-1]}$ is defined in \Cref{eqn:nb_prob}. \Cref{eqn:nb_aasl_mu} and \Cref{eqn:nb_aasl_alpha} are further multiplied by a shrinkage factor to obtain the respective AASL. Details of the derivation can be found in Appendix A.4.

To summarize and to provide an easy reference to different step-length approaches in this paper, here is a list of abbreviations of possible options for obtaining the step length for a given parameter in boosting GAMLSS:
\begin{itemize}
  \item F: fixed step length for any distribution parameter in all boosting iterations. In this paper, we use $\nu=0.1$ if the fixed step-length approach is considered;
  \item LS: shrunk optimal step length determined via line search (\cite{Zhang2022Adaptive});
  \item BL: adaptive step length obtained by rescaling a reference step length based on the ratio of base-learner norms (\cite{daub2025balanced});
  \item A: (semi-)analytical formulas for Gaussian distribution in \cite{Zhang2022Adaptive} (i.e. \Cref{eqn:gaussian_aasl_mu_v2} multiplied by shrinkage factor 0.1 for $\mu$ and 0.05 for $\sigma$) or approximate analytical solution for location parameter of negative binomial distribution and scale parameter of Weibull distribution in \cite{daub2025balanced};
  \item AA: asymptotic analytical step length proposed in Section~\ref{sec:method_AA}.
\end{itemize}

\begin{figure}[ht]
\centering
\includegraphics[width=\textwidth]{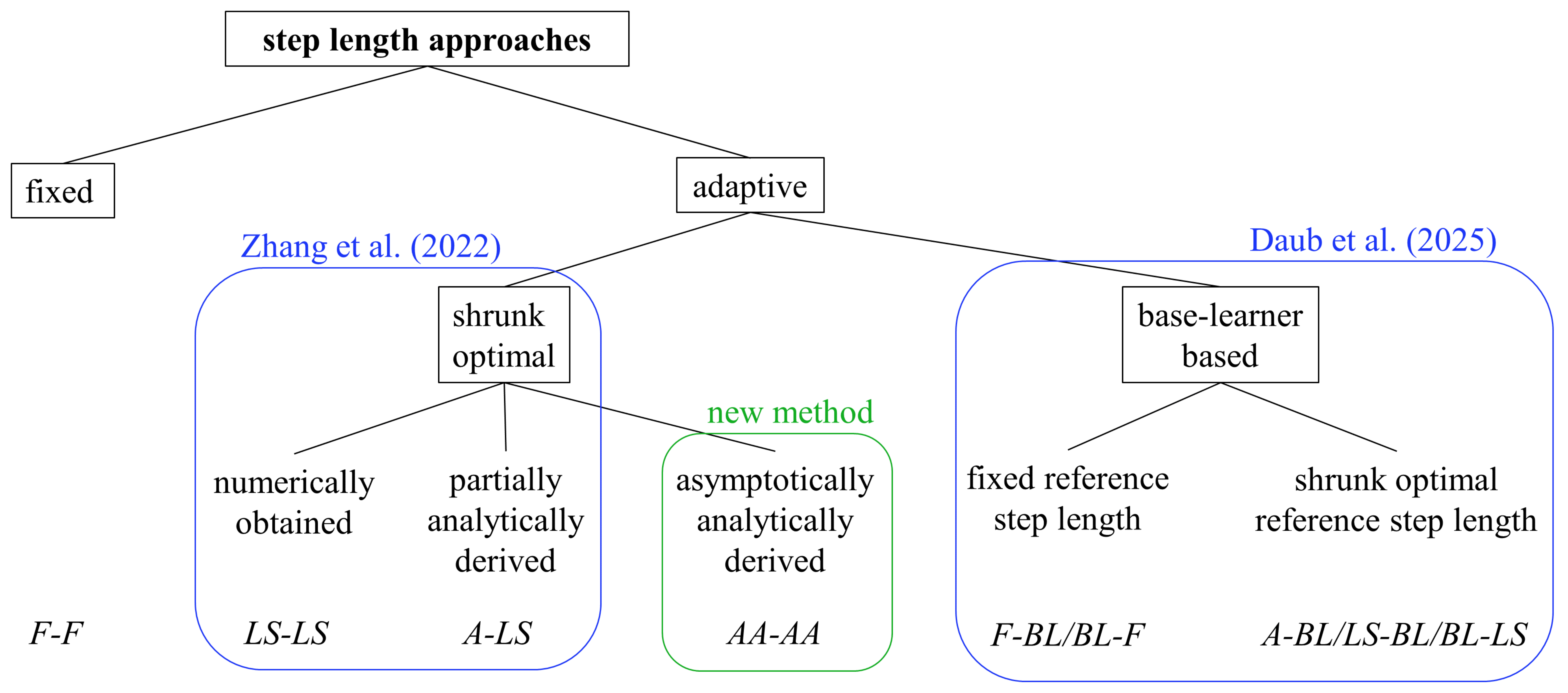}
\caption{Overview of different step-length approaches in boosting algorithm for a GAMLSS model with two distribution parameters.}
\label{fig:overview_sl}
\end{figure}

For GAMLSS with two distribution parameters, the overall step-length strategy can be specified by combining the approaches used for $\theta_1$ and $\theta_2$, respectively, separated by a hyphen. For example, the abbreviation F-BL denotes a boosting algorithm employing a fixed step length for $\theta_1$ and a base-learner based adaptive step length for $\theta_2$. Figure~\ref{fig:overview_sl} provides an overview of different combinations of step-length approaches considered in this work.

\section{Simulation study}
\label{sec:simulation}

In this section, we evaluate the performance of the proposed asymptotic analytical step-length strategy in a simulation study. The evaluation is conducted on three representative response distributions, namely the Gaussian, AFT-Weibull, and negative binomial distributions, covering continuous, survival, and count outcomes, respectively. For each distribution, both low-dimensional and high-dimensional settings are considered. The comparative methods include several adaptive step-length methods and the fixed step-length approach. These approaches are compared in terms of variable selection, effect estimation and computational efficiency. Among the adaptive step-length approaches, the shrunk optimal step length obtained by numerical line search (LS-LS) serves as the benchmark because it provides so far the most generally applicable numerical solution to the optimization problem in \Cref{eqn:LS}. The primary objective of the simulation study is not to outperform LS-LS, but to analyze whether the proposed AASL approach (AA-AA) is able to achieve comparable statistical performance while reducing the computational burden. Therefore, the simulation study addresses the following three questions:
\begin{enumerate}[label=(\roman*)]
    \item Do adaptive step-length strategies in general produce more balanced variable selection across distribution parameters than the conventional fixed step lengths?
    \item Does the proposed AA-AA provide sufficiently accurate approximation to the step lengths obtained by benchmark method LS-LS?
    \item Can the proposed AA-AA approximate the statistical performance of LS-LS in terms of variable selection and effect estimation while requiring substantially less computation time?
\end{enumerate}

\subsection{Gaussian distribution}

We first consider the Gaussian location-scale setting with a moderately large variance in \cite{daub2025balanced}. Specifically, $n=500$ observations are generated according to
$$Y_i \sim \mathcal{N}(\mu_i,\sigma_i^2),$$
where the location and scale parameters are given by
\begin{align*}
    \mu_i &= x_{1i} + 2x_{2i} + 0.5x_{3i} - x_{4i}, \\
    \log(\sigma_i) &= 2 + 0.2x_{3i} + 0.1x_{4i} - 0.1x_{5i} - 0.2x_{6i}.
\end{align*}
$x_1, \ldots, x_6$ are generated independently from a uniform distribution on $[-1,1]$. Consequently, only $x_3$ and $x_4$ 
influence both distribution parameters, whereas the remaining informative covariates affect either the location or the scale parameter exclusively. We additionally generate 0, 100, or 600 non-informative covariates independently from the same uniform distribution. The scenario with 600 non-informative variables represents a high-dimensional setting, in which the number of covariates exceeds the number of observations.
 
Five step-length strategies are compared: F-F, LS-LS (search interval is [0, 100] for both parameters based on preliminary investigations of the analytical solutions), A-A, A-BL and AA-AA. The optimal stopping iteration is determined by 10-fold cross-validation using the negative log-likelihood as the predictive risk criterion. For all adaptive step-length approaches, the maximum number of boosting iterations considered during cross-validation is set to 500, which is found to provide a sufficiently large search range. Because the fixed step-length approach converges considerably more slowly, the corresponding upper limit is increased to 5000 iterations. In total, 100 simulation runs are conducted.

\begin{figure}[ht]
\centering
\includegraphics[width=0.9\textwidth]{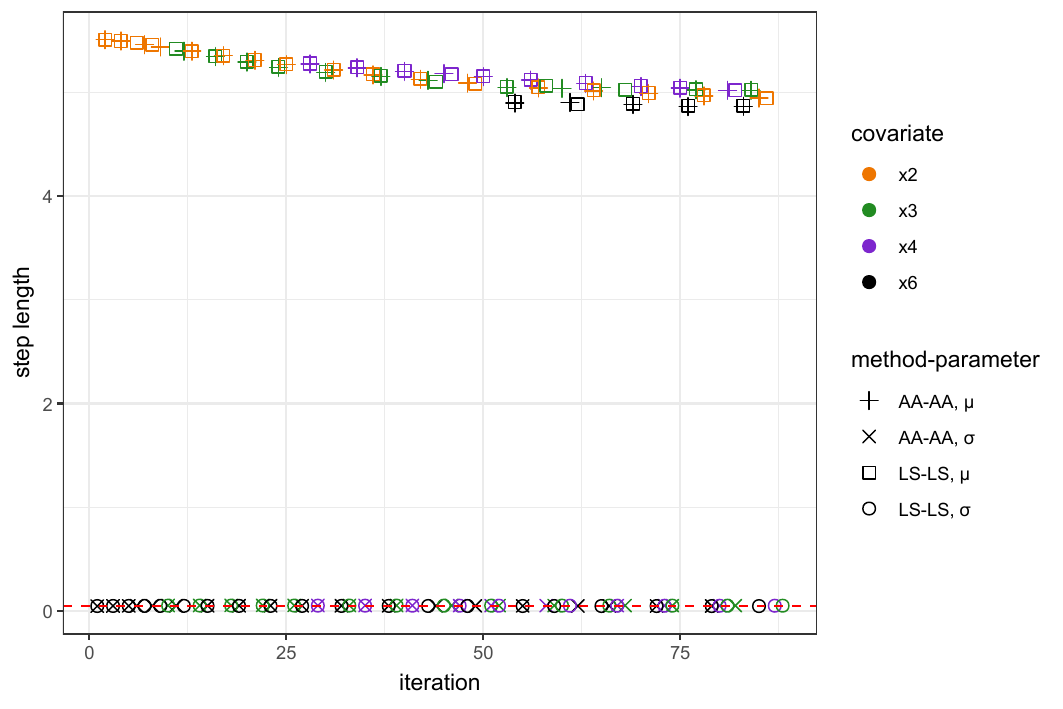}
\caption{Direct comparison of the step lengths obtained by AA-AA and LS-LS for one simulation run without additional non-informative covariates in the Gaussian simulation setting. The red dashed line represents the shrunk approximate limit for the step length of $\sigma$ (0.05) proposed by \cite{Zhang2022Adaptive}.}
\label{fig:gaus_sl_AAvsLS}
\end{figure}

Figure~\ref{fig:gaus_sl_AAvsLS} compares the step lengths used by AA-AA and LS-LS throughout the boosting process for a randomly selected simulation run without additional non-informative covariates. We can observe that in a large proportion of the updates, the step lengths via AA-AA coincide with the step lengths via the LS-LS benchmark for both distribution parameters, meaning that in most cases the same covariate of the same predictor is updated in the same boosting iteration with nearly identical step lengths. Moreover, step lengths for the scale predictor obtained by both methods are very close to 0.05, which is in accordance with the shrunk approximate limit of \cite{Zhang2022Adaptive}. 

\begin{figure}[ht]
\centering
\includegraphics[width=\textwidth]{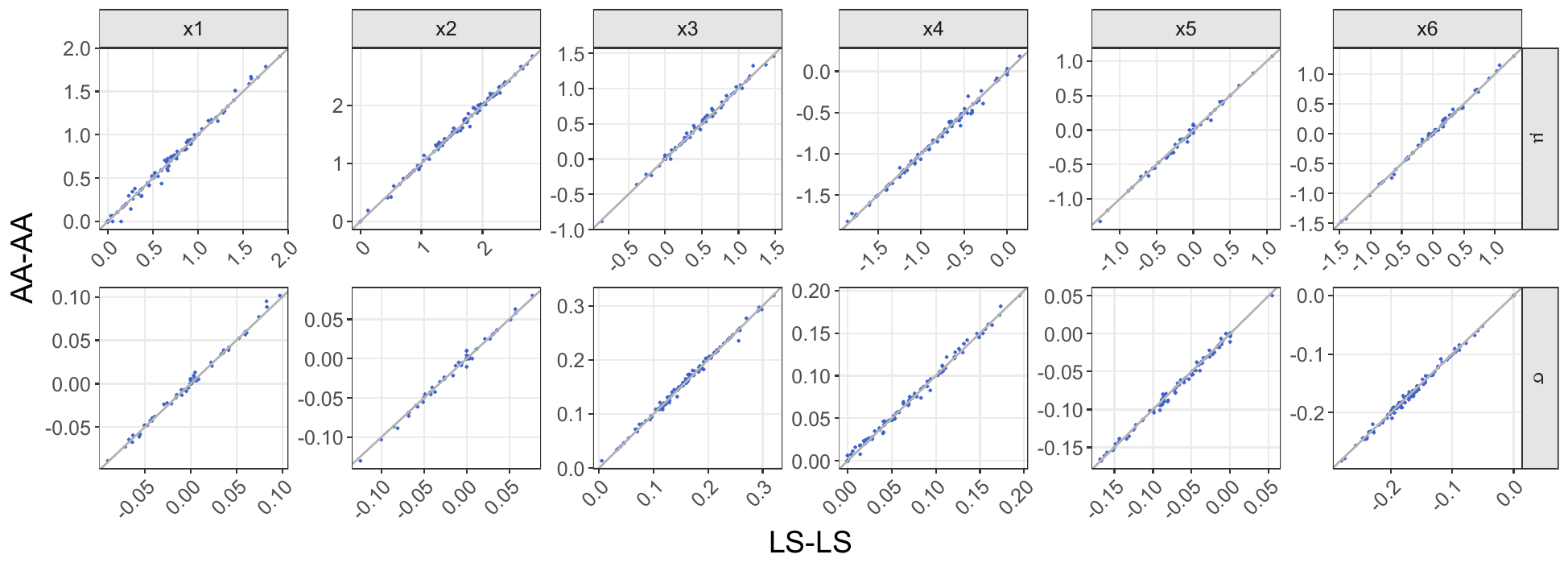}
\caption{Direct comparison of the coefficient estimates by AA-AA and LS-LS for the 100 simulation runs without additional non-informative covariates in the Gaussian simulation setting.}
\label{fig:gaus_coef_AAvsLS}
\end{figure}

Such close step lengths obtained by AA-AA and LS-LS consequently lead to similar coefficient estimates. We directly compare the coefficient estimates in all 100 simulation runs without additional non-informative covariates obtained by AA-AA with those obtained by LS-LS in Figure~\ref{fig:gaus_coef_AAvsLS}. For all the six informative covariates, the estimated coefficient pairs lie along the identity line, indicating excellent agreement between the two approaches.

\begin{figure}[ht]
\centering
\includegraphics[width=\textwidth]{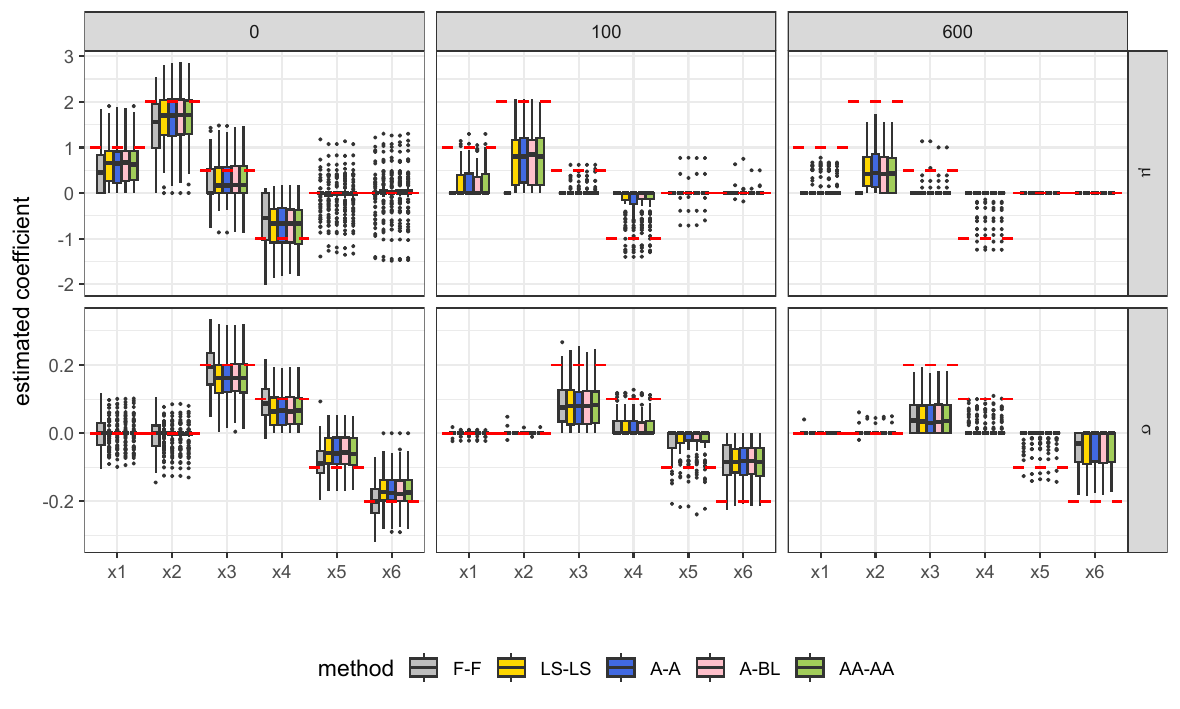}
\caption{Distribution of the coefficient estimates from 100 simulation runs in the Gaussian simulation setting for different number of additional non-informative covariates (columns). The red dashed lines represent the true coefficients.}
\label{fig:gaus_coef}
\end{figure}

Figure~\ref{fig:gaus_coef} further compares the estimated coefficient distributions obtained by all five step-length strategies under all simulation scenarios. As expected for component-wise gradient boosting, all methods exhibit the inherent shrinkage effect associated with early stopping, resulting in coefficient estimates that are systematically biased towards zero. The amount of shrinkage increases with the number of non-informative covariates due to the increasing difficulty to identify the informative variables. A clear difference is observed between the fixed and adaptive step-length strategies. Under F-F, the coefficients for $\mu$ are regularized considerably more strongly than the coefficients for $\sigma$, indicating an imbalance in parameter updates and thus in the degree of shrinkage across the two sub-models. This discrepancy becomes increasingly pronounced as the dimensionality increases. In contrast, all adaptive step-length approaches produce a much more comparable degree of shrinkage across the two predictors, suggesting that the competing sub-models are regularized in a more balanced manner. It should be noted that adaptive step lengths primarily affect the relative amount of regularization between the distribution parameters, whereas the overall regularization strength is still governed by the stopping iteration selected by cross-validation. These findings are consistent with what has been observed in \cite{daub2025balanced} under the Gaussian setting. Little difference can be observed among the four adaptive step-length strategies. 

\begin{figure}[ht]
\centering
\includegraphics[width=\textwidth]{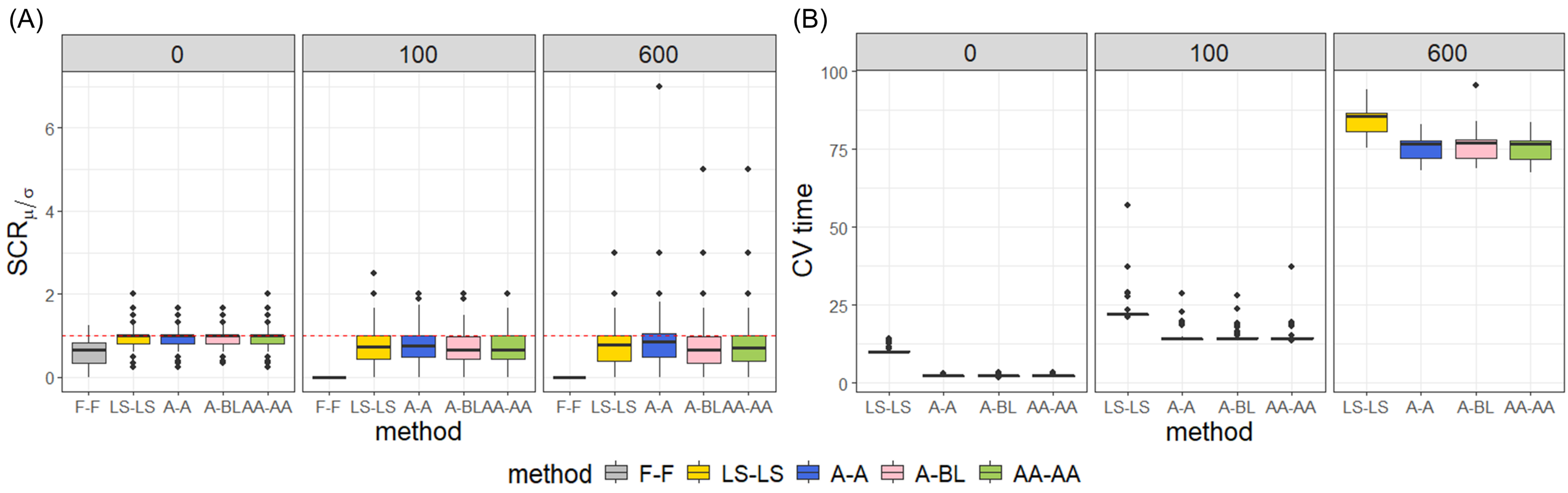}
\caption{Distribution of (A) the ratio of numbers of selected covariates for $\mu$ relative to $\sigma$ ($\text{SCR}_{\mu/\sigma}$) and (B) running time for 10-fold cross-validations from 100 simulation runs under the Gaussian simulation setting for different number of additional non-informative covariates (columns). The dashed line in (A) indicates the benchmark SCR of value 1. The running time in (B) measures how long it takes in minutes to run the cross-validation on a computer with 4-core CPU and 16G memory. }
\label{fig:gaus_scr_time}
\end{figure}

The improved balance achieved by adaptive step lengths is further illustrated by the ratio of the number of covariates selected for the location predictor relative to the scale predictor, i.e. $\text{SCR}_{\mu/\sigma}$, in Figure~\ref{fig:gaus_scr_time}(A). Since the true data-generating model contains four informative covariates for each distribution parameter, a balanced estimation procedure is expected to yield an $\text{SCR}_{\mu/\sigma}$ close to one. As shown in Figure~\ref{fig:gaus_scr_time}(A), in the setting without additional non-informative covariates, all adaptive step-length strategies produce median $\text{SCR}_{\mu/\sigma}$ values very close to one. In contrast, F-F exhibits a median $\text{SCR}_{\mu/\sigma}$ below one, reflecting a tendency to select more covariates for the scale predictor than for the location predictor. This imbalance becomes increasingly pronounced as the number of non-informative covariates grows. In settings with 100 or 600 additional noise variables, the location predictor is frequently not updated at all by F-F before the algorithm terminates, resulting in zero values of $\text{SCR}_{\mu/\sigma}$. This behavior can be explained by the update mechanism of the non-cyclical boosting algorithm with fixed step lengths. During the early boosting iterations, updates are predominantly assigned to the scale predictor because they yield larger reduction in the empirical risk. Only after the scale predictor has nearly converged updates are shifted towards the location predictor. As the dimensionality increases, however, cross-validation selects progressively earlier stopping iterations to avoid overfitting induced by the numerous non-informative covariates. Consequently, the location predictor often receives too few updates before the algorithm stops, leading to the pronounced imbalance observed for F-F. In contrast, all adaptive step-length strategies maintain $\text{SCR}_{\mu/\sigma}$ values close to one across all simulation settings, demonstrating a substantially more balanced updates and selection of covariates between the two sub-models. These findings are consistent with the observations reported by \cite{Zhang2022Adaptive} and \cite{daub2025balanced} for Gaussian location-scale models. In addition, AA-AA produces results that are very similar to those of LS-LS, indicating that the asymptotic approximation successfully preserves the balanced update behavior of shrunk optimal step length via line search. Apart from SCR, variable selection performance is further assessed by the numbers of false negatives and false positives (see Figure A.1 and A.2 in Appendix). The adaptive step-length approaches exhibit very similar variable selection performance. Consistent with the results of SCR, F-F yields more false negatives in $\eta_{\mu}$ and more false positives in $\eta_{\sigma}$ than its adaptive counterparts. This again reflects the tendency of F-F to prioritize updates of the scale predictor over those of the location predictor, leading to an imbalanced parameter update and variable selection process.

Lastly, we compare the computational cost of the different adaptive step-length approaches based on the runtime of the 10-fold cross-validation procedure (Figure~\ref{fig:gaus_scr_time}(B)). F-F is excluded from this comparison because it requires a substantially larger maximum number of boosting iterations during cross-validation. As expected, LS-LS is the most computationally demanding method due to the repeated line searches required to determine the optimal step length in every boosting iteration. In contrast, the remaining adaptive approaches rely exclusively on analytical expressions and therefore exhibit very similar computational costs. As the number of non-informative covariates increases, the runtime rises for all methods because a larger number of candidate base-learners must be evaluated in each boosting iteration before selecting the optimal update. 

Overall, the Gaussian simulation confirms that compared with the conventional fixed step-length approach, all adaptive methods achieve more balanced estimation. Moreover, our proposed asymptotic analytical step length attains comparable statistical performance as shrunk optimal step length via line search at a substantially lower computational cost (see also the three aims proposed at the beginning of Section~\ref{sec:simulation}).

\subsection{Non-Gaussian distributions}
\label{sec:sim_non_gaus}

We start with an AFT-Weibull model for right-censored survival data. We follow \cite{daub2025balanced} to generate the underlying survival time, and use the same mechanism to independently generate corresponding censoring time. In this way the overall censoring proportion in our simulated data is approximately 50\%. Specifically, for $i=1, \dots, n$,
\begin{align*}
    &\log(T_i) = \mu_i + \sigma_i\varepsilon_i, \quad \log(C_i) = \mu_i + \sigma_i\tilde{\varepsilon}_i, \\
    &\mu_i = 0.6+0.15x_{1i} - 0.2x_{2i} + 0.4x_{3i} - 0.25x_{4i}, \\
    &\log(\sigma_i) = 0.15x_{3i} - 0.15x_{4i} + 0.1x_{5i} - 0.1x_{6i}, \\
    &\varepsilon_i, \tilde{\varepsilon}_i \sim \text{standard Gumbel (minimum)}, \\
    &\tilde{T}_i = \min(T_i, C_i),\text{ and } \delta_i = I(T_i \leq C_i).
\end{align*}

Similar to  the Gaussian setting, we consider scenarios with 0, 100, and 600 additional non-informative covariates; all covariates are  generated independently from $U(-1,1)$. The step-length strategies for comparison include F-F, LS-LS (search interval is [0, 50] for both parameters based on preliminary investigations of asymptotic analytical step lengths), F-BL, BL-F and AA-AA. A-A is omitted from the comparison due to lack of an analytical solution in existing literature. Also no analytical reference step length has been derived for AFT-Weibull under the base-learner approach in \cite{daub2025balanced}, we thus include both F-BL and BL-F with a fixed reference step length of 0.1. The maximum number of boosting iterations during cross-validation is set to 500 for LS-LS and AA-AA, and to 5000 for F-BL, BL-F, and F-F.

\begin{figure}[ht]
\centering
\includegraphics[width=0.9\textwidth]{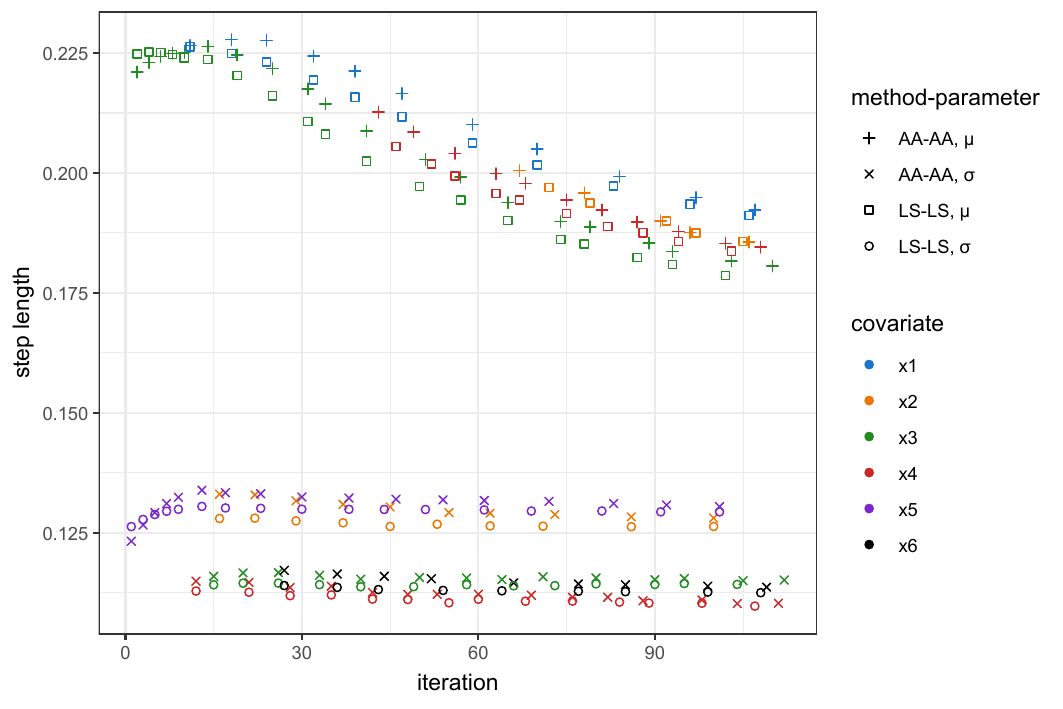}
\caption{Direct comparison of the step lengths obtained by AA-AA and LS-LS for a random simulation run without additional non-informative covariates in the AFT Weibull simulation setting .}
\label{fig:aftwb_sl_AAvsLS}
\end{figure}

Similar to the Gaussian setting, we compare the step lengths by AA-AA and LS-LS from one simulation run in Figure~\ref{fig:aftwb_sl_AAvsLS}. The step-length trajectories for AA-AA and LS-LS exhibit a similar overall pattern, although the overlap is less pronounced than that for the Gaussian case. This discrepancy is likely attributable to the first-order Taylor approximation used in deriving the asymptotic step lengths. Although higher-order approximations could potentially improve the agreement, they would substantially increase both the analytical complexity and the computational cost. Given that the estimated coefficients from these two approaches remain in close agreement, with most estimates lying close to the identity line (Figure~A.3), our asymptotic analytical step length appears to provide a good enough compromise between accuracy and computational ease.

\begin{figure}[ht]
\centering
\includegraphics[width=0.9\textwidth]{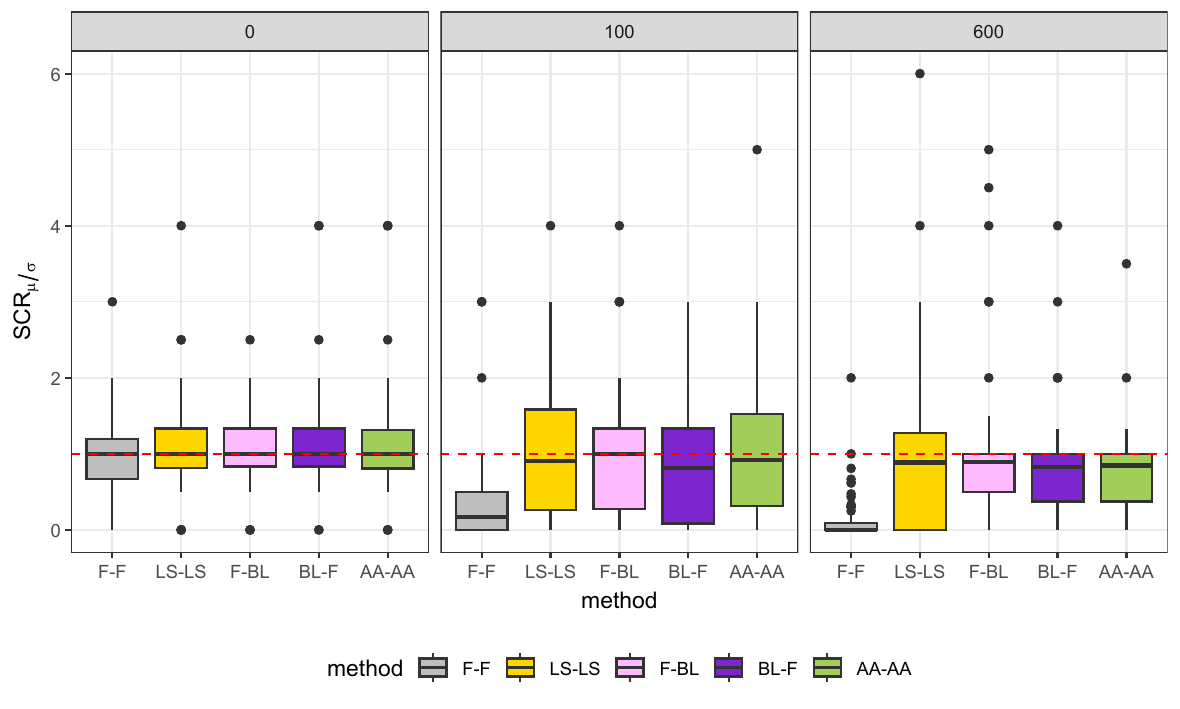}
\caption{Distribution of the ratio of numbers of selected covariates for $\mu$ relative to $\sigma$ ($\text{SCR}_{\mu/\sigma}$) under the AFT Weibull simulation setting for different number of additional non-informative covariates (columns). The dashed line indicates the benchmark SCR of 1. }
\label{fig:aftwb_scr}
\end{figure}

Next, as shown in Figure~\ref{fig:aftwb_scr}, the adaptive step-length approaches again produce a more balanced overall model than the fixed step-length approach as reflected by their $\text{SCR}_{\mu/\sigma}$ closer to 1. Other results on the estimated coefficients, and the numbers of false negatives and false positives (Figure~A.4-A.6) also demonstrate the advantage of balanced updates for adaptive step-length approaches over the fixed step-length approach. No substantial differences are observed among the adaptive methods with respect to effect estimation or variable selection.

Finally, the runtime comparison again demonstrates the computational advantage of AA-AA over LS-LS. The median cross-validation time in minutes is 12.5 for LS-LS and 4.3 for AA-AA when there is no non-information covariates, 24.4 for LS-LS and 13.4 for AA-AA when including 100 non-informative covariates, and 81.6 for LS-LS and 70.6 for AA-AA when including 600 non-informative covariates. By replacing repeated numerical line searches with closed-form analytical expressions, AA-AA substantially reduces the computational cost while maintaining essentially the same estimation and variable selection performance.

Next we consider a negative binomial location-scale model for count data with
$$Y_i \sim \mathcal{NB}(\mu_i,\alpha_i),$$
where $\mathbb{E}[Y_i] = \mu_i \text{ and }\operatorname{Var}(Y_i) = \mu_i + \alpha_i\mu_i^2$. Same as \cite{daub2025balanced},
\begin{align*}
    \log(\mu_i) &= -0.5-0.5x_{1i} + 0.3x_{2i} + 0.5x_{4i} - 0.3x_{5i}, \\
    \log(\alpha_i) &= 0.6x_{2i} - 0.6x_{3i} - 0.4x_{5i} + 0.4x_{6i}.
\end{align*}
Following their setting, we also generate n=500 observations where $x_1$, $x_2$, $x_3$ are sampled independently from $U(-1,1)$ and $x_4$, $x_5$, $x_6$ independently follow a Bernoulli distribution with $p=0.5$. As before we additionally consider scenarios with 0, 100, 600 non-informative covariates generated from $U(-1,1)$. Since no analytical optimal step lengths are available for the negative binomial model, A-A is again omitted from the comparison. \cite{daub2025balanced} derived an approximate analytical reference step length for $\mu$ which can be used as reference step length. We therefore compare F-F, LS-LS (search interval is [0, 50] for both parameters based on preliminary investigations of the asymptotic analytical step lengths), A-BL and AA-AA in this setting. The maximum number of boosting iterations is 500 for adaptive step-length methods and 5000 for F-F.

\begin{figure}[ht]
\centering
\includegraphics[width=\textwidth]{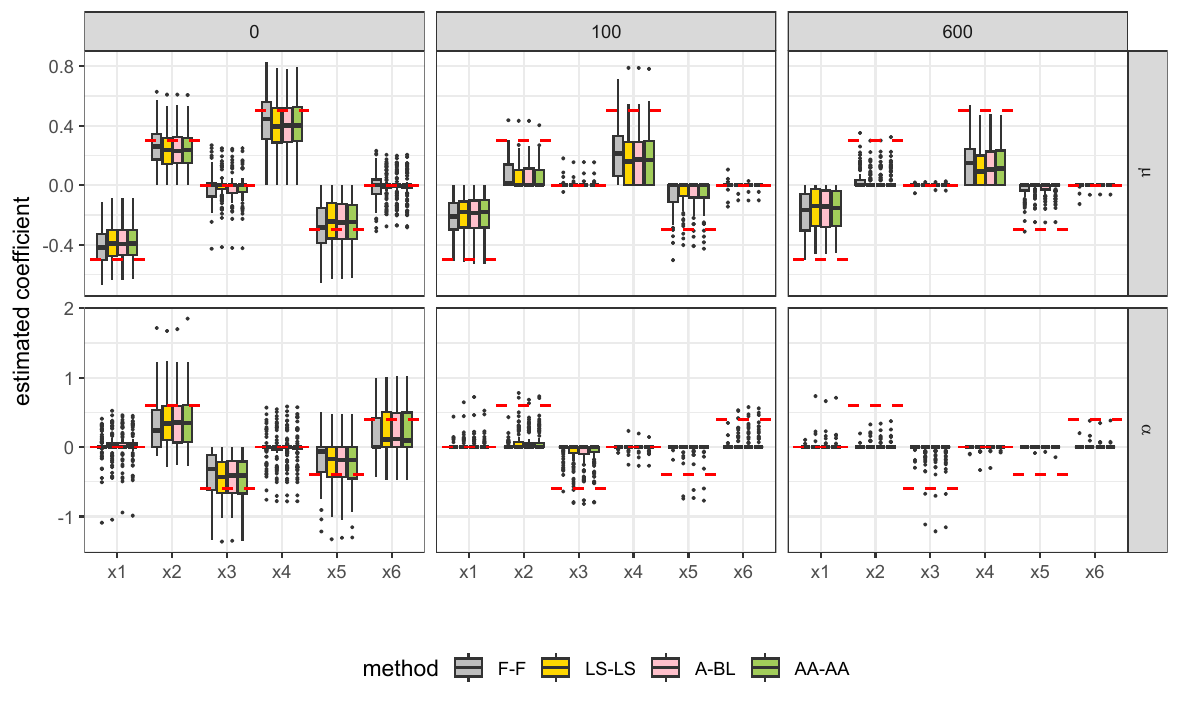}
\caption{Distribution of the coefficient estimates from 100 simulation runs in the negative binomial simulation setting for different number of additional non-informative covariates (columns). The red dashed lines represent the true coefficients.}
\label{fig:nb_coef}
\end{figure}

The simulation results are largely consistent with those observed for the Gaussian and AFT-Weibull settings. As shown in Figure~\ref{fig:nb_coef}, all methods exhibit the characteristic coefficient shrinkage of statistical boosting, which becomes more pronounced as the number of non-informative covariates increases. Compared with the adaptive step-length approaches, F-F again yields an imbalanced degree of regularization between the two sub-models, with less shrinkage for $\eta_{\mu}$ and more shrinkage for $\eta_{\alpha}$. This imbalance is likewise reflected in the variable selection measures. In Figure~A.8-A.10, while the adaptive approaches produce very similar distributions of $\text{SCR}_{\mu/\alpha}$, false positives, and false negatives, the fixed step-length approach consistently favors updates of $\eta_{\mu}$, resulting in larger $\text{SCR}_{\mu/\alpha}$, more false negatives for $\eta_{\alpha}$ and more false positives for $\eta_{\mu}$.

Comparison on estimated coefficients and step lengths between AA-AA and LS-LS in Figures~A.11 and A.12 shows similar results as in the AFT-Weibull setting. The step-length trajectories for these two approaches exhibit a similar overall pattern, while slight differences are observed between the step lengths derived by the two approaches for individual iterations. But general agreement on the estimated coefficients still confirms that AA-AA can be considered as a good approximation to LS-LS.

Finally, the runtime comparison (Figure~A.13) verifies the expected computational advantages of AA-AA over LS-LS. AA-AA is slightly slower than A-BL due to its evaluation of rather complex expression for $\alpha$, but we would think their runtime is still comparably similar especially when comparing both to that of LS-LS. 

\subsection{Summary of simulation results}

To summarize our simulation study, across all three considered response distributions, namely Gaussian, AFT-Weibull, and negative binomial, the results lead to a consistent conclusion that can answer all the three questions proposed at the beginning of Section~\ref{sec:simulation}: Compared with the conventional fixed step-length strategy, adaptive step-length methods achieve substantially more balanced estimation across the distributional sub-models. Moreover, the proposed asymptotic analytical step-length approach (AA-AA) consistently reproduces the estimation accuracy and variable selection behavior of the numerical line-search benchmark (LS-LS), but relies solely on closed-form analytical expressions. Consequently, AA-AA alleviates the computational burden associated with repeated numerical optimization while retaining the statistical advantages of optimally adapted step lengths. These findings indicate that the proposed method could provide a practical and computationally efficient adaptive step-length strategy for boosting GAMLSS over a broad range of response distributions.

\section{Real data applications}
\label{sec:real_data}

\subsection{Modelling the survival time for diffuse large-B-cell lymphoma patients}

As the first application, we consider the diffuse large B-cell lymphoma (DLBCL) data collected by \cite{rosenwald2002use}. The data comprise survival information for $n=222$ patients who received chemotherapy. During follow-up, 127 patients experienced the event of death, whereas the remaining 95 observations were right-censored. The median survival time from Kaplan-Meier plot is 4.1 years. Each patient is classified into different risk groups according to the International Prognostic Index (IPI) (\cite{ruppert2020international}). 82 patients belong to the low-risk group, 108 to the medium-risk group, and 32 to the high-risk group. Consistent with clinical expectations, patients with lower IPI scores exhibit a lower event rate and longer observed survival times than those in the higher-risk groups. Summary statistics for the overall cohort and for each risk group are provided in Appendix Table~A.1. The IPI classification is included as a dummy coded covariate with medium-risk group as reference. The data also includes $7,401$ microarray gene expression measurements. Therefore, this data set constitutes a high-dimensional data setting. The preprocessing of the data follows \cite{mayr2014evolution}.  We analyze the data using an AFT-Weibull model.  We further split the data to training and test sets at 2:1 ratio for 100 times. For each split, we perform boosting on the training set and evaluate prediction performance on the independent test set.

We compare the same five step-length methods as in the AFT-Weibull simulation study (Section~\ref{sec:sim_non_gaus}): F-F, LS-LS (over [0, 20] for $\mu$ and [0, 10] for $\sigma$ based on preliminary investigations of the asymptotic analytical step lengths), F-BL, BL-F and AA-AA. The stopping iteration is selected by 10-fold cross-validation with a maximum of 200 boosting iterations. 

\begin{figure}[ht]
\centering
\includegraphics[width=\textwidth]{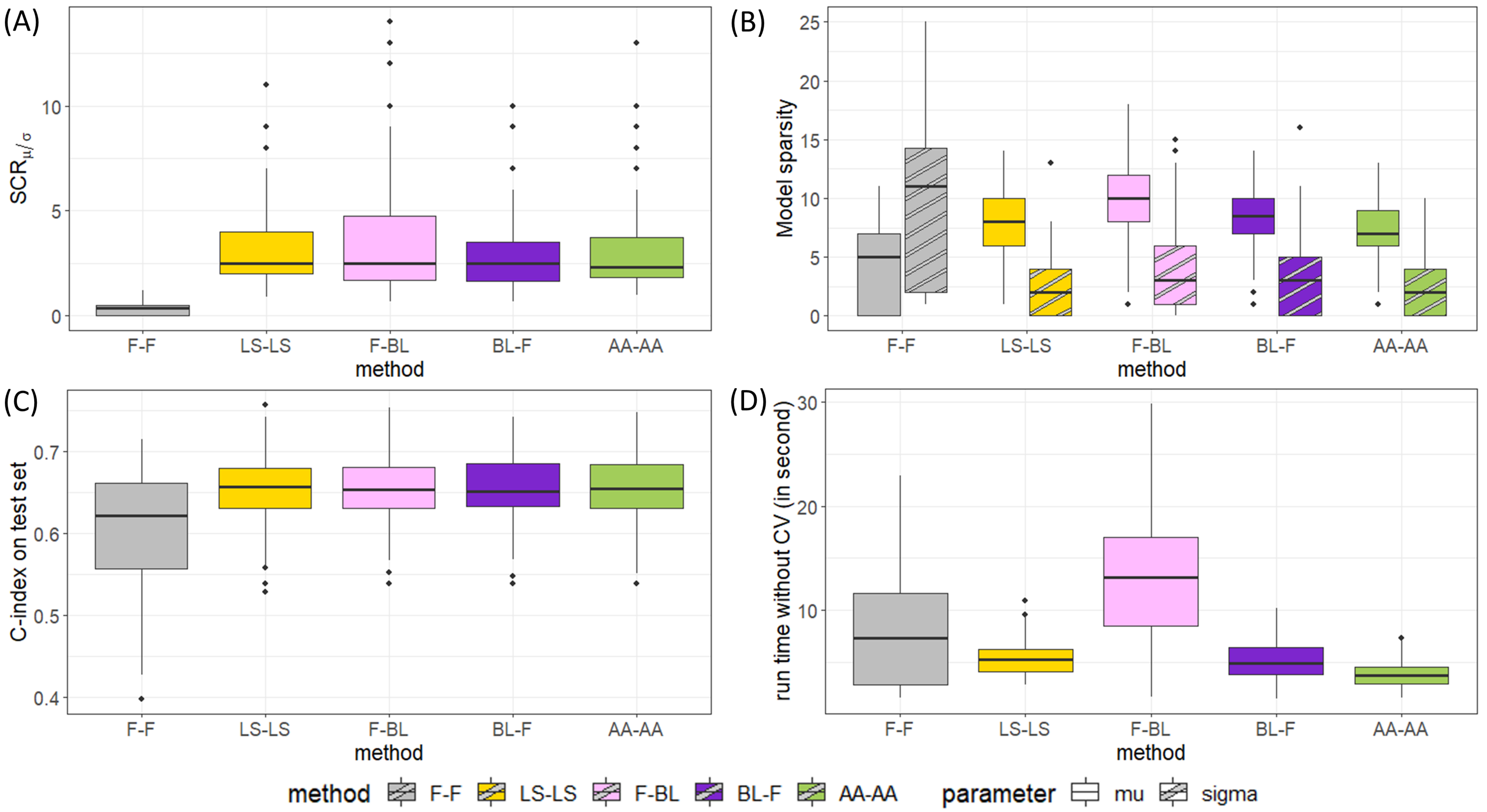}
\caption{Comparison of various step-length approaches based on results of 100 splits on the diffuse large-B-cell lymphoma data. (A) $\text{SCR}_{\mu/\sigma}$ (the ratio of number of covariates selected for $\mu$ to number of covariates selected for $\sigma$); (B) absolute number of covariates selected for $\mu$ and for $\sigma$; (C)  Uno's C-index; (D) boosting time without cross-validation in seconds. }
\label{fig:aftwb_rd}
\end{figure}

Figure~\ref{fig:aftwb_rd}(A) shows the $\text{SCR}_{\mu/\sigma}$ for 100 splits. The four adaptive step-length approaches exhibit similar median values, although some differences in variability are observed. In contrast, F-F yields substantially smaller $\text{SCR}_{\mu/\sigma}$, indicating a markedly different allocation of model complexity between the two distribution parameters. To better understand this behavior, Figure~\ref{fig:aftwb_rd}(B) reports the absolute numbers of variables selected for the two sub-models. All adaptive approaches select more variables for $\mu$ than for $\sigma$, whereas F-F exhibits the opposite pattern. This reversal explains why the $\text{SCR}_{\mu/\sigma}$ for F-F falls below one, while the adaptive approaches consistently produce values above one. Among the adaptive approaches, the base-learner based methods (F-BL and BL-F) tend to produce less sparse models than the benchmark LS-LS, suggesting that the fixed reference step length may be overly conservative for this data set. In contrast, the proposed AA-AA method closely matches LS-LS with respect to both $\text{SCR}_{\mu/\sigma}$ and model sparsity, providing further evidence that the proposed asymptotic approximation successfully reproduces the behavior of the numerically optimized step-length strategy.

We next compare the predictive performance of different step-length methods using Uno's C-index (\citep{uno2011c}), which measures the concordance between the predicted risk scores and the observed survival times while accounting for censoring. A value of one indicates perfect discrimination, whereas a value of 0.5 corresponds to random prediction (\citep{schmid2012comparison}). As shown in Figure~\ref{fig:aftwb_rd}(C), the four adaptive step-length approaches achieve nearly identical predictive performance. On the contrary, F-F yields a lower median C-index and substantially greater variability (skewed towards lower values), indicating inferior and less stable predictive performance.

Figure~\ref{fig:aftwb_rd}(D) shows the computation time. As expected, methods involving fixed step lengths (F-F, BL-F and F-BL) generally require longer runtime because they need considerably more boosting iterations before reaching the optimal stopping point. The proposed AA-AA method again requires less computation time than the benchmark LS-LS, demonstrating the computational benefit of replacing numerical line search with the proposed asymptotic analytical approximation. Notably, AA-AA is also the fastest among all methods considered in this application.

\subsection{Modelling the number of doctor's visits in Australia}

We next illustrate the proposed method using data about doctor's visits in Australia. The response variable is the number of doctor visits, which is modelled using a negative binomial location-scale model with separate predictors for the mean and dispersion parameters. The data comprise 5,190 individuals from the Australian Health Survey conducted in 1977--1978 (\cite{cameron1988microeconometric}). A total of 16 explanatory variables are available, primarily describing an individual's health status and health insurance coverage. The health-related covariates include, among others, the number of days with reduced activity (\texttt{actdays}), indicators of chronic health conditions (\texttt{chcond1}, \texttt{chcond2}), and information on recent medication use (\texttt{prescrib}, \texttt{medicine}). Health insurance status is represented by several indicator variables, where the standard public insurance serves as the reference category. Individuals classified as \texttt{levyplus} have private insurance with enhanced coverage, whereas those in the \texttt{freepoor} and \texttt{freepera} groups are exempt from the insurance levy, for example because of low income or old age, while receiving healthcare services comparable to those covered by the standard insurance scheme. The data are publicly available in the R package \texttt{bivpois} (\cite{karlis2005bivariate}). An overview of the different variables including short explanations as well as summary statistics can be found in Appendix Table A.2 and A.3.

Four step-length strategies, namely F-F, LS-LS, A-BL and AA-AA are compared. For LS-LS, the line search is performed over the intervals [0, 20] for $\mu$ and [0, 100] for $\alpha$, which were determined based on preliminary investigations of the asymptotic analytical step lengths. The stopping iteration is selected by 10-fold cross-validation, allowing a maximum of 5,000 boosting iterations.

Table~\ref{tab:nb_realdata_coef} presents the coefficient estimates and the number of covariates selected for each sub-model by different step-length strategies. Several covariates are selected only in one of the two sub-models. For example, \texttt{sex} and the number of consultations with non-doctor health professionals (\texttt{nondocco}) are included only in $\eta_{\mu}$, whereas some other variables contribute to both the mean and the dispersion. Notably, the number of illnesses during the past two weeks (\texttt{illness}) and the number of prescribed medications used in the past two days (\texttt{prescrib}) exhibit relatively large positive effects on the mean and negative effects on the dispersion, indicating that individuals with poorer recent health tend to have more doctor visits while the variability in visit frequency decreases after accounting for the mean. Overall, the three adaptive approaches (LS-LS, A-BL and AA-AA) yield highly consistent coefficient estimates, whereas F-F exhibits noticeable deviations for several covariates. This pattern is also reflected in the complexity of the fitted sub-models. The adaptive approaches select a comparable number of covariates for the mean and dispersion, while F-F includes considerably more covariates in the mean predictor than in the dispersion predictor, suggesting a less balanced allocation of model complexity across the two distribution parameters.

\begin{table}[!h]
\centering
\caption{Coefficient estimates for the Australian health care data applying different step-length approaches. The stopping iterations are determined by 10-fold cross-validation with 5000 maximum number of iterations. The last row (sparsity) shows the number of covariates selected for each sub-model by different step-length methods.}
\label{tab:nb_realdata_coef}
\begin{tabular}{lcccc|cccc}
\toprule
                  & \multicolumn{4}{c|}{$\eta_{\mu}$}                                & \multicolumn{4}{c}{$\eta_{\alpha}$}                             \\ \cline{2-9} 
                  & F-F & LS-LS & A-BL & AA-AA & F-F & LS-LS & A-BL & AA-AA \\ \hline
(intercept)       & -1.505          & -1.429         & -1.445        & -1.436       & 0.378           & 0.565          & 0.546         & 0.540        \\
sex               & 0.140          & 0.078          & 0.088         & 0.087        & 0              & 0              & 0             & 0            \\
age               & 0              & 0              & 0             & 0            & 0              & 0              & 0             & 0            \\
income            & 0              & 0              & 0             & 0            & 0              & 0              & 0             & 0            \\
levyplus          & 0.034              & 0              & 0             & 0        & -0.351         & -0.321         & -0.327        &  -0.318       \\
freepoor          & -0.347              & 0              & -0.031        & 0       & 0.564          & 1.021          & 0.962         & 0.933        \\
freepera          & 0.048               & 0              & 0.008         & 0        & -0.257         & -0.220         & -0.232        & -0.229       \\
illness           & 0.145          & 0.126          & 0.128         & 0.125        & -0.091         & -0.157         & -0.143        & -0.135       \\
actdays           & 0.109          & 0.104          & 0.105         & 0.104        & 0.012         & -0.006         & -0.005        & -0.006        \\
hscore            & 0.026          & 0.017          & 0.019         & 0.018        & 0         & -0.003         & -0.002        & -0.003            \\
chcond1           & 0.040          & 0.007              & 0.013         & 0        & 0         & -0.030         & -0.034        & -0.029            \\
chcond2           & 0.003              & 0              & 0             & 0        & 0              & 0              & 0             & 0            \\
nondocco          & 0.029          & 0.025          & 0.026         & 0.025        & 0              & 0              & 0             & 0            \\
hospadmi          & 0.140          & 0.126          & 0.127         & 0.127        & 0.115              & 0          & 0.009         & 0.017        \\
hospdays          & 0.003          & 0.001          & 0.002         & 0.001        & 0.003          & 0.002          & 0.003         & 0.002        \\
medicine          & -0.030              & 0              & 0             & 0       & -0.025         & -0.025         & -0.032        & -0.039       \\
prescrib          & 0.168          & 0.146          & 0.144         & 0.149        & -0.325         & -0.433         & -0.402        & -0.386       \\ \hline
\textbf{sparisty} & 14             & 9             & 11            & 8            & 9             & 10             & 11            & 11            \\ \bottomrule
\end{tabular}
\end{table}

\begin{figure}[ht]
\centering
\includegraphics[width=0.9\textwidth]{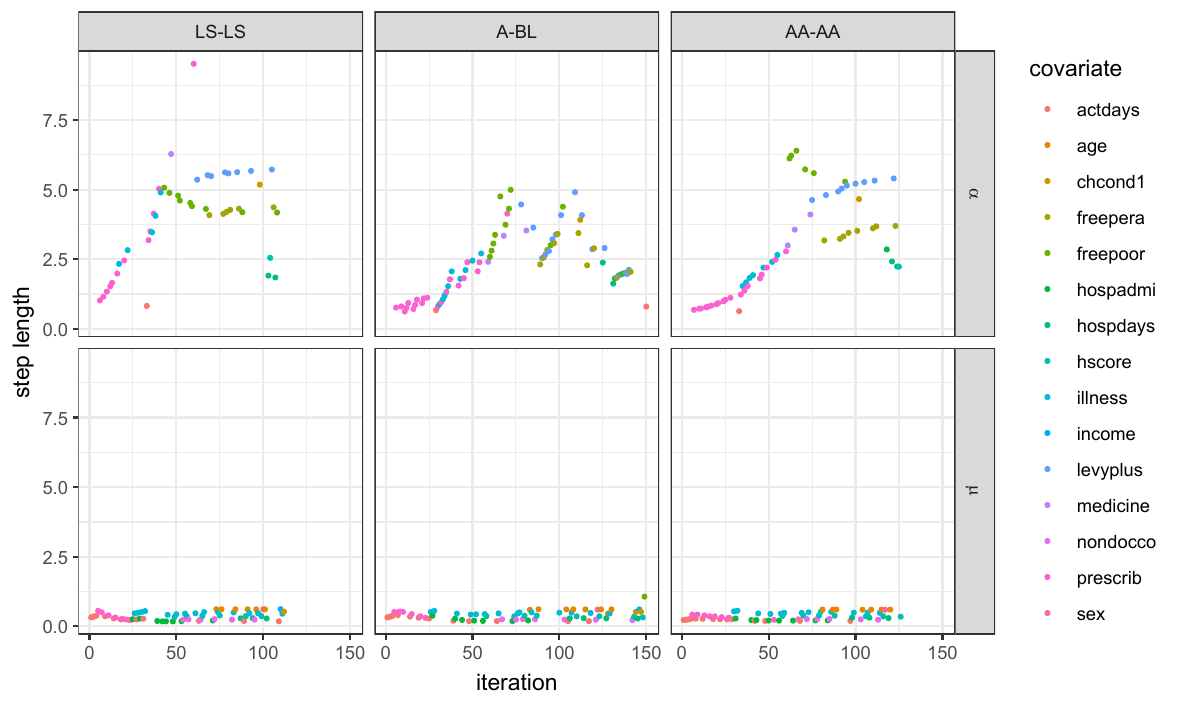}
\caption{Step-lengths trajectories over the boosting iterations for different parameters (rows) obtained by different adaptive step-length approaches (columns). Different colors represent different updated covariates. }
\label{fig:nb_rd_asl}
\end{figure}

To further compare the adaptive step-length strategies, Figure~\ref{fig:nb_rd_asl} displays the step-length trajectories over the boosting iterations for the three adaptive approaches. Overall, the trajectory of the proposed AA-AA method resembles the one obtained by the benchmark LS-LS approach. In particular, the two methods exhibit a highly similar sequence of updated covariates and comparable step-length magnitudes for both distribution parameters. The agreement is especially pronounced for the mean predictor, while for dispersion  AA-AA captures the overall trend of LS-LS despite showing slightly smaller step lengths in some iterations. In contrast, the base-learner approach (A-BL) exhibits more noticeable deviations from LS-LS, both in the order of updated covariates and in the resulting step lengths. These results indicate that the proposed asymptotic approximation provides a closer surrogate to the numerically optimized step lengths than the existing base-learner based strategy.

\begin{figure}[ht]
\centering
\includegraphics[width=\textwidth]{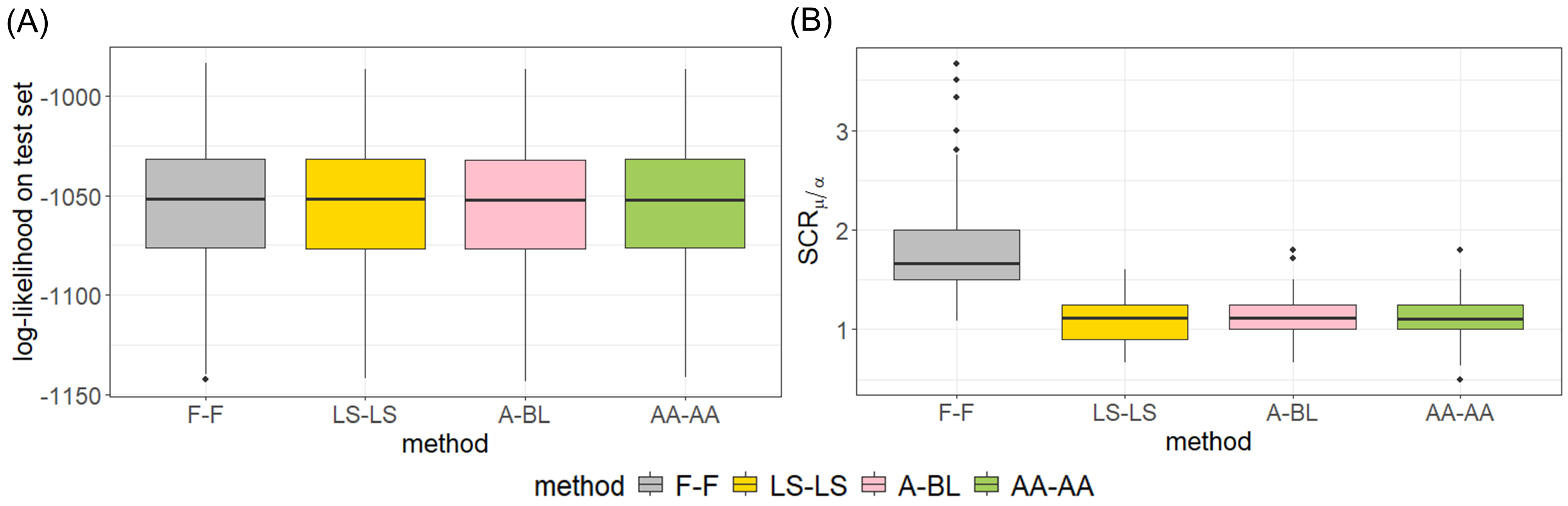}
\caption{Results of 100 splits on the Australian health care data. (A) Prediction performance measured by log-likelihood on the test sets. (B)  $\text{SCR}_{\mu/\alpha}$ (the ratio of number of covariates selected for $\mu$ to number of covariates selected for $\alpha$.)}
\label{fig:nb_rd_predict_scr}
\end{figure}

To assess predictive performance as well as balance of variable selection and computational efficiency, we repeatedly split the data into training and test sets at a ratio of 2:1. For each split, the optimal stopping iteration was determined by 10-fold cross-validation on the training data, after which the model was refitted on the entire training set up to the selected stopping iteration. Predictive performance was then evaluated on the corresponding test set using log-likelihood. As shown in Figure~\ref{fig:nb_rd_predict_scr}(A), all four approaches achieve comparable predictive performance, indicating that the proposed asymptotic analytical step length does not compromise predictive accuracy. In contrast, clear differences are observed in the balance between the two sub-models (Figure~\ref{fig:nb_rd_predict_scr}(B)). While the three adaptive step-length approaches yield similar distributions of $\text{SCR}_{\mu/\alpha}$ close to one, F-F consistently produces larger values of $\text{SCR}_{\mu/\alpha}$, reflecting its tendency to select more covariates for mean than for dispersion. Boosting time is summarized in Table~\ref{tab:nb_rd_time}. As expected, AA-AA substantially reduces the runtime compared with the benchmark LS-LS. F-F requires the longest computation time because its comparatively small update size results in considerably more boosting iterations before reaching the optimal stopping point. This observation is consistent with the step-length trajectories shown in Figure~\ref{fig:nb_rd_asl}, where the adaptive step lengths are generally larger than the fixed value of 0.1 used by F-F. 

Overall, the analysis on the number of doctor's visits in Australia leads to conclusions consistent with those from previous analyses. The proposed AA-AA approach leads to comparable effect estimation, variable selection, and predictive performance as the benchmark LS-LS, while substantially reducing the computational cost.

\begin{table}[ht]
\centering
\caption{Quantiles of the run times until stopping iteration without cross-validation in seconds for 100 splits on the Australian health care data.}
\label{tab:nb_rd_time}
\begin{tabular}{lcccc}
\toprule
 & F-F & LS-LS & A-BL & AA-AA \\
\midrule
1st Quartile & 3.338 & 1.228 & 0.513 & 0.679 \\
Median & 4.342 & 1.507 & 0.623 & 0.780\\
3rd Quartile & 7.946 & 1.747 & 0.834 & 0.948\\
\bottomrule
\end{tabular}
\end{table}

\section{Conclusion and discussion}
\label{sec:conclu}

Boosting  has become an attractive estimation tool for distributional regression models as GAMLSS because it simultaneously performs variable selection and effect estimation. In the last years, the non-cyclical update scheme gained popularity as it avoids the extensive tuning required by its cyclical counterpart. Particularly for the non-cyclical version but also for the cyclical one, using a common fixed step length for all distribution parameters could lead to unbalanced updates across different distribution parameters, resulting in unequal regularization and potentially inferior variable selection and estimation performance. Several adaptive step-length strategies have been proposed to address this issue. While shrunk optimal step lengths numerically obtained by line search provide a general solution, this strategy is computationally expensive. Existing analytical solutions are only available for a small number of selected distribution parameters, whereas the recently proposed base-learner based approach requires several design choices, such as selecting a reference parameter and specifying its reference step length.

We proposed a new asymptotic analytical step-length approach that provides a closed-form approximation to the shrunk optimal step length for any distribution parameter within the GAMLSS framework. The proposed method employs a first-order asymptotic approximation under certain conditions, resulting in a simple analytical expression that can be derived once the derivative of the residual with respect to the predictor is available. Consequently, the proposed approach avoids numerical line searches while remaining applicable to arbitrary response distributions and distribution parameters. Our implementation of the boosting algorithm with asymptotic analytical step lengths is available online at \url{https://github.com/wuqiongruby/gamboostlss_asl}.

The simulation studies under Gaussian, AFT-Weibull and negative binomial models consistently demonstrated that the proposed asymptotic analytical step-length approach closely resembles the statistical performance of the benchmark numerical line search method in terms of the coefficient estimates and variable selection behavior, while substantially reducing the computational cost. Moreover, all adaptive step-length methods result in considerably more balanced updates across the distributional sub-models than the conventional fixed step-length approach, confirming that adaptive step lengths effectively address the imbalance introduced by a common fixed step length. These findings are further supported by two real data applications involving survival and count data, which also illustrate that the proposed method is readily applicable to high-dimensional settings and the performance (e.g., run time, predictive performance) is satisfactory.

\begin{figure}[ht]
\centering
\includegraphics[width=\textwidth]{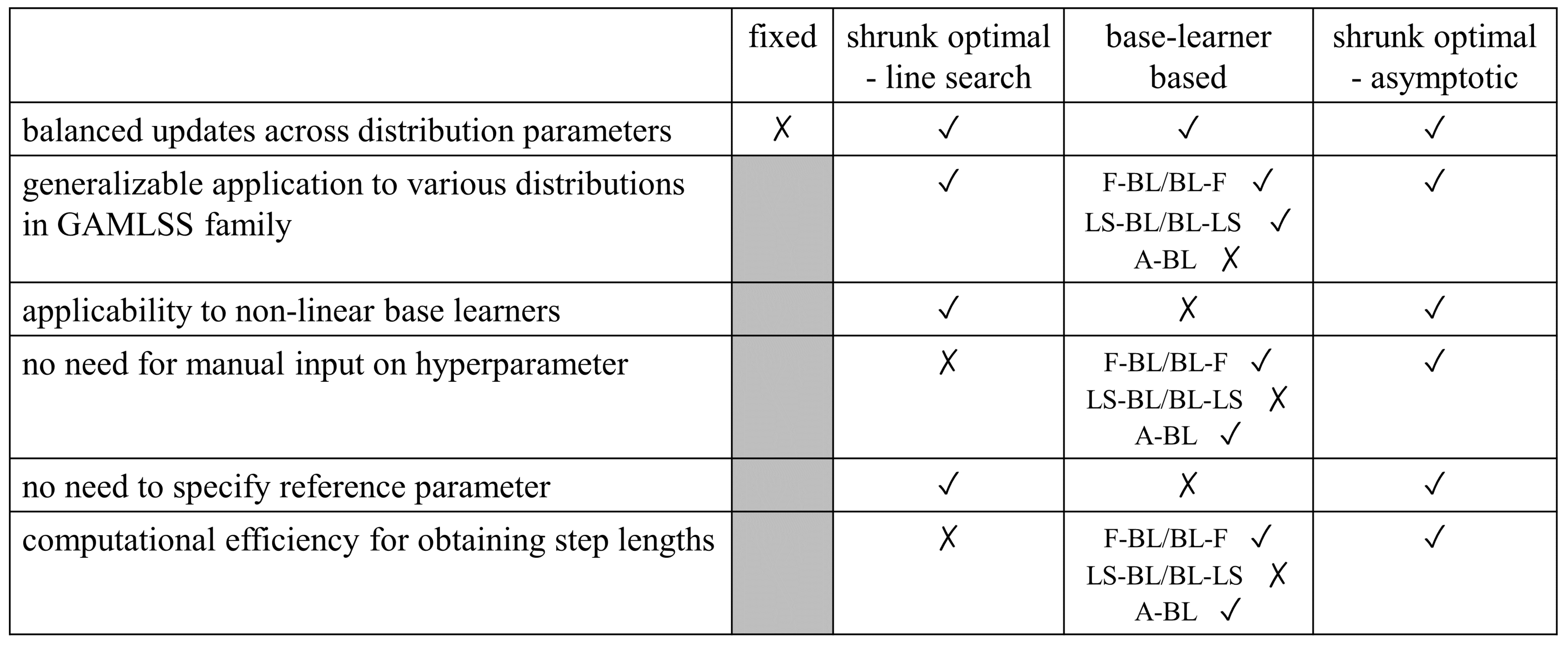}
\caption{Comparison of different step-length methods for boosting GAMLSS.}
\label{fig:method_compare}
\end{figure}

Overall, the comparison in Figure~\ref{fig:method_compare} highlights the strengths and limitations of the available step-length strategies. Taken together, our asymptotic analytical step-length approach is a promising tool to be considered as part of the routine setup for boosting GAMLSS in the future, solving one of the remaining methodological issues by avoiding time-consuming line search.

Despite the encouraging empirical results, several limitations of the proposed approach are worth to be mentioned. First, the asymptotic analytical step length is not theoretically guaranteed to be positive in every iteration. In the current implementation, we therefore employ a simple safeguard by replacing negative step lengths with 0.1. Notably, this situation did not occur in any of the simulation studies or real data applications in this paper. Nevertheless, a rigorous theoretical characterization of the conditions under which positivity is guaranteed would provide valuable insights for the implementation. Second, although the proposed AA-AA approach closely reproduces the performance of benchmark LS-LS method, small differences between the corresponding step lengths are still observed. These discrepancies are likely attributable to the first-order Taylor approximation. Future work could therefore investigate the approximation error more formally, for example by deriving its asymptotic order relative to the numerically optimized solution. Such theoretical insights may suggest simple corrections rather than higher-order approximations, which could further improve the accuracy of the proposed step lengths while avoiding increased computational complexity.

Several directions for future research arise from the present work. First, this paper has primarily focused on linear effects to facilitate a direct comparison with existing adaptive step-length methods, but the proposed asymptotic analytical step-length approach is not restricted to linear base-learners. An important next step is therefore to investigate its application to more flexible base-learners, such as penalized splines or spatial effects. Second, while we have derived analytical approximations for several commonly used GAMLSS distributions, the proposed framework is general and can be extended to many other distributions in GAMLSS family. Deriving asymptotic analytical step lengths for additional distributions and incorporating them into the \texttt{gamboostLSS} package would further improve the accessibility and practical applicability of the proposed methodology.

In summary, this work re-emphasizes that the choice of step lengths is a crucial component of  boosting algorithms for GAMLSS. Despite the well-documented limitations of fixed step length, it remains the default choice in many applications because existing adaptive alternatives are with substantial computational costs or implementation constraints. By deriving general analytical approximations to the optimal adaptive step lengths, we provide a method that combines the statistical advantages of numerical line search with the computational efficiency and ease of implementation required for routine use. We hope that the proposed asymptotic analytical step-length approach will encourage a shift from fixed to adaptive step lengths and contribute to making more balanced and efficient algorithms the standard practice for boosting GAMLSS.

\section*{Data Availability Statement}
The diffuse large B-cell lymphoma survival data are openly available, see \cite{rosenwald2002use}. The Australian health care count data are openly available in the R package \texttt{bivpois}. 

\section*{Disclosure Statement}
No potential conﬂict of interest was reported by the authors.

\section*{Funding}
The work on this article was supported by the Deutsche Forschungsgemeinschaft (DFG, grant number 534238115).




\bibliographystyle{myplainnat}
\bibliography{reference}

\end{document}


\maketitle

\section{General derivation of asymptotic analytical step length}

The optimal adaptive step length for a chosen base learner $j^\ast$ at step $m$ for distributional parameter $\theta_k$ can be derived by solving the optimization problem
\begin{align}
\label{eqn:optim_prob}
\nu^{*[m]}_{j^\ast,\theta_k}
:=
\arg\min_{\nu} \sum_{i=1}^{n}
\rho\!\left( y_i, \hat{\eta}^{[m-1]}_{\theta_k}(\bm{x}_{i})+\nu\cdot\hat{h}^{[m]}_{j^\ast,\theta_k}(x_{ij^\ast}) \right).
\end{align}

The first-order condition is
\begin{align*}
\frac{\partial}{\partial \nu}
\sum_{i=1}^{n}
\rho\!\left( y_i, \hat{\eta}^{[m-1]}_{\theta_k}(\bm{x}_{i})+\nu\cdot\hat{h}^{[m]}_{j^\ast,\theta_k}(x_{ij^\ast}) \right)
=0.
\end{align*}

The chain rule yields
\begin{align}
\label{eqn:foc}
-\sum_{i=1}^{n}
r_{\theta_k}\!\left(
y_i, \hat{\eta}^{[m-1]}_{\theta_k}(\bm{x}_{i})+\nu\cdot\hat{h}^{[m]}_{j^\ast,\theta_k}(x_{ij^\ast}) \right)
\hat{h}^{[m]}_{j^\ast,\theta_k}(x_{ij^\ast})
=0,
\end{align}
where $r_{\theta_k}(y, \boldsymbol{\eta}) = -\frac{\partial \rho(y,\boldsymbol{\eta})}
{\partial \eta_{\theta_k}}$ denotes the residual on $\theta_k$ which is defined as the negative gradient of loss function with respect to $\eta_{\theta_k}$.

When $m$ becomes large, it is expected that $\hat{h}^{[m]}_{j^\ast,\theta_k}(x_{ij^\ast})$ becomes small, thus with a bounded step length $\nu$, $\nu\cdot\hat{h}^{[m]}_{j^\ast,\theta_k}(x_{ij^\ast})$ is expected to be small. For small $\nu\cdot\hat{h}^{[m]}_{j^\ast,\theta_k}(x_{ij^\ast})$, a first-order Taylor approximation gives
\begin{align}
&\quad r_{\theta_k}\!\left(
y_i, \hat{\eta}^{[m-1]}_{\theta_k}(\bm{x}_{i})+\nu\cdot\hat{h}^{[m]}_{j^\ast,\theta_k}(x_{ij^\ast})
\right) \nonumber \\
&\approx
r_{\theta_k}\!\left( y_i, \hat{\eta}^{[m-1]}_{\theta_k}(\bm{x}_{i}) \right)
+ \left. \frac{\partial r_{\theta_k}(y, \boldsymbol{\eta})}{\partial \eta_{\theta_k}} \right|_{
\boldsymbol{\eta} = \hat{\boldsymbol{\eta}}^{[m-1]}_i}
\nu\cdot\hat{h}^{[m]}_{j^\ast,\theta_k}(x_{ij^\ast}) \nonumber \\
& = r_{\theta_k, i}^{[m-1]} + \left. \frac{\partial r_{\theta_k}(y, \boldsymbol{\eta})}{\partial \eta_{\theta_k}} \right|_{
\boldsymbol{\eta} = \hat{\boldsymbol{\eta}}^{[m-1]}_i}
\nu\cdot\hat{h}^{[m]}_{j^\ast,\theta_k}(x_{ij^\ast}). \label{eqn:taylor_appox}
\end{align}

We denote $r_{\theta_k}\!\left( y_i, \hat{\eta}^{[m-1]}_{\theta_k}(\bm{x}_{i}) \right) = r_{\theta_k}\!\left( y_i, \hat{\boldsymbol{\eta}}^{[m-1]}_i \right)$ as $r_{\theta_k, i}^{[m-1]}$ for simplicity and substitute the first-order Taylor approximation (\Cref{eqn:taylor_appox}) into the first-order condition (\Cref{eqn:foc}) and obtain
\begin{align*}
\sum_{i=1}^{n}
\left[
r_{\theta_k, i}^{[m-1]} \hat{h}^{[m]}_{j^\ast,\theta_k}(x_{ij^\ast})
+ \nu\cdot(\hat{h}^{[m]}_{j^\ast,\theta_k}(x_{ij^\ast}))^2
\left. \frac{\partial r_{\theta_k}(y, \boldsymbol{\eta})}{\partial \eta_{\theta_k}} \right|_{
\boldsymbol{\eta} = \hat{\boldsymbol{\eta}}^{[m-1]}_i}
\right]
=0.
\end{align*}

Hence, the asymptotic approximation to the optimal solution of \Cref{eqn:optim_prob} is
\begin{align}
\label{eqn:aasl_general}
\nu^{*[m]}_{j^\ast,\theta_k}
= -\frac{ \displaystyle\sum_{i=1}^{n} r_{\theta_k, i}^{[m-1]} \hat{h}^{[m]}_{j^\ast,\theta_k}(x_{ij^\ast}) }{ 
\displaystyle\sum_{i=1}^{n} (\hat{h}^{[m]}_{j^\ast,\theta_k}(x_{ij^\ast}))^2
\left. \frac{\partial r_{\theta_k}(y, \boldsymbol{\eta})}{\partial \eta_{\theta_k}} \right|_{
\boldsymbol{\eta} = \hat{\boldsymbol{\eta}}^{[m-1]}_i}
}.
\end{align}

Further shrinkage can be applied to obtain the asymptotic analytical step length (AASL) for the boosting update
\begin{align}
\nu^{[m]}_{j^\ast,\theta_k} = \lambda\nu^{*[m]}_{j^\ast,\theta_k},
\end{align}
where $\lambda$ is the shrinkage factor and typically $\lambda=0.1$. If $\nu^{[m]}_{j^\ast,\theta_k}<0$, use $0.1$ for the boosting update instead as a safeguard.

\section{AASL for Gaussian distribution}

For a Gaussian location-scale model, suppose we have
\begin{align}
Y_i &\sim \mathcal{N}(\mu_i,\sigma_i^2), \qquad i=1,\ldots,n,\\
\mu_i &= \eta_{\mu_i}, \qquad
\log(\sigma_i)=\eta_{\sigma_i}.
\end{align}
The log-likelihood is
\begin{align*}
\ell(\mu_i, \sigma_i | \bm{x}_i, y_i)
&=
\log\left(
\frac{1}{\sqrt{2\pi}\sigma_i}
\exp\left( -\frac{(y_i-\mu_i)^2}{2\sigma_i^2} \right)
\right) \\
&\propto
-\log(\sigma_i) - \frac{(y_i-\mu_i)^2}{2\sigma_i^2}.
\end{align*}
Hence the loss is
\begin{align}
\rho(y_i,\boldsymbol{\eta}_i)
=
-\ell(\mu_i, \sigma_i | \bm{x}_i, y_i)
\propto
\log(\sigma_i) + \frac{(y_i-\mu_i)^2}{2\sigma_i^2}
= \eta_{\sigma_i} + \frac{ (y_i-\eta_{\mu_i})^2 }{ 2\exp(2\eta_{\sigma_i}) }.
\end{align}
The residuals are calculated as negative gradients of loss functions
\begin{align}
r_{\mu_i}
&=
-\frac{ \partial \rho(y_i,\boldsymbol{\eta}_i) }{ \partial \eta_{\mu_i} }
= \frac{ y_i-\eta_{\mu_i} }{ \exp(2\eta_{\sigma_i}) }, \label{eqn:gaussian_residuals_mu}
\\
r_{\sigma_i}
&=
-\frac{ \partial \rho(y_i,\boldsymbol{\eta}_i) }{ \partial \eta_{\sigma_i} }
= \frac{ (y_i-\eta_{\mu_i})^2 }{ \exp(2\eta_{\sigma_i}) } - 1. \label{eqn:gaussian_residuals_sigma}
\end{align}

\subsection{AASL for $\mu$}

According to the general formula for AASL in \Cref{eqn:aasl_general}, the asymptotic optimal solution for $\mu$ can be obtained as
\begin{align*}
\nu_{j^\ast,\mu}^{*[m]}
=
-\frac{
\displaystyle\sum_{i=1}^{n} r_{\mu_i}^{[m-1]} \hat{h}^{[m]}_{j^\ast,\mu}(x_{ij^\ast})
}{
\displaystyle\sum_{i=1}^{n} (\hat{h}^{[m]}_{j^\ast,\mu}(x_{ij^\ast}))^2
\cdot
\left. \frac{\partial r_{\mu_i}}{\partial \eta_{\mu_i}} \right|_{\eta_{\mu_i}=\hat\eta_{\mu_i}^{[m-1]}, \eta_{\sigma_i}=\hat\eta_{\sigma_i}^{[m-1]}}
}
\end{align*}
From \Cref{eqn:gaussian_residuals_mu}, we have
\[
\frac{\partial r_{\mu_i}}{\partial \eta_{\mu_i}} =
 - \frac{1}{\exp\!\left(2\eta_{\sigma_i}\right)}.
\]
Therefore, we have the asymptotic optimal solution for $\mu$ as
\begin{align}
\label{eqn:gaussian_aasl_mu_v1}
\nu_{j^\ast,\mu}^{*[m]}
=
\frac{
\displaystyle\sum_{i=1}^{n} r_{\mu_i}^{[m-1]} \hat{h}^{[m]}_{j^\ast,\mu}(x_{ij^\ast})
}{
\displaystyle\sum_{i=1}^{n} (\hat{h}^{[m]}_{j^\ast,\mu}(x_{ij^*}))^2
\cdot
\dfrac{1}{\exp\!\left(2\hat{\eta}_{\sigma_i}^{[m-1]}\right)}
}.
\end{align}
If $h^{[m]}_{j^\ast,\mu}(x_{ij^\ast})$ corresponds to a unpenalized linear base-learner, we have
\[
r_{\mu_i}^{[m-1]} = \hat{h}^{[m]}_{j^\ast,\mu}(x_{ij^\ast}) + \varepsilon_i
\]
with $\sum_{i=1}^n \hat{h}^{[m]}_{j^\ast,\mu}(x_{ij^\ast})\varepsilon_i = 0$. Hence, in this special case \Cref{eqn:gaussian_aasl_mu_v1} can be further simplified to
\begin{align}
\nu_{j^\ast,\mu}^{*[m]}
&=
\frac{
\displaystyle\sum_{i=1}^{n} (\hat{h}_{j^\ast,\mu}^{[m]}(x_{ij^*}))^2
}{
\displaystyle\sum_{i=1}^{n} (\hat{h}_{j^\ast,\mu}^{[m]}(x_{ij^*}))^2
\cdot
\dfrac{1}{\exp\!\left(2\hat{\eta}_{\sigma_i}^{[m-1]}\right)}
} \nonumber \\
&=
\frac{
\displaystyle\sum_{i=1}^{n} (\hat{h}_{j^\ast,\mu}^{[m]}(x_{ij^*}))^2
}{
\displaystyle\sum_{i=1}^{n} \frac{ (\hat{h}_{j^\ast,\mu}^{[m]}(x_{ij^*}))^2 }{ (\hat\sigma_i^{[m-1]})^2 }
}. \label{eqn:gaussian_aasl_mu_v2}
\end{align}
\Cref{eqn:gaussian_aasl_mu_v2} is the same as the exact analytical solution for $\mu$ derived in \cite{Zhang2022Adaptive}. Therefore, our derivation can be reconciled with their exact analytical solution on $\mu$ in the Gaussian case when linear base learners are considered. The AASL for $\mu$ is further calculated by multiplying \Cref{eqn:gaussian_aasl_mu_v1} or \Cref{eqn:gaussian_aasl_mu_v2} by the shrinkage factor $\lambda=0.1$. 

\subsection{AASL for $\sigma$}
Now we derive the AASL for $\sigma$ for Gaussian distribution. According to the general formula in \Cref{eqn:aasl_general}, the asymptotic optimal solution for $\sigma$ is calculated as
\begin{align}
\nu_{j^\ast,\sigma}^{*[m]}
=
-\frac{
\displaystyle\sum_{i=1}^{n} r_{\sigma_i}^{[m-1]} \hat{h}^{[m]}_{j^\ast,\sigma}(x_{ij^\ast})
}{
\displaystyle\sum_{i=1}^{n} (\hat{h}^{[m]}_{j^\ast,\sigma}(x_{ij^\ast}))^2
\cdot
\left. \frac{\partial r_{\sigma_i}}{\partial \eta_{\sigma_i}}
\right|_{\eta_{\mu_i}=\hat\eta_{\mu_i}^{[m-1]}, \eta_{\sigma_i}=\hat\eta_{\sigma_i}^{[m-1]}}
}
\end{align}
From \Cref{eqn:gaussian_residuals_sigma} we have
\begin{align*}
\frac{\partial r_{\sigma_i}}{\partial \eta_{\sigma_i}} =
- 2\frac{(y_i-\eta_{\mu_i})^2}{\exp(2\eta_{\sigma_i})}.
\end{align*}
It follows that the general asymptotic optimal solution for $\sigma$ is
\begin{align}
\nu_{j^\ast,\sigma}^{*[m]}
&=
\frac{
\displaystyle\sum_{i=1}^{n} r_{\sigma_i}^{[m-1]} \hat{h}^{[m]}_{j^\ast,\sigma}(x_{ij^\ast})
}{
\displaystyle 2\sum_{i=1}^{n} (\hat{h}^{[m]}_{j^\ast,\sigma}(x_{ij^\ast}))^2
\left(
\frac{ (y_i-\hat{\eta}_{\mu_i}^{[m-1]})^2 }{ \exp(2\hat{\eta}_{\sigma_i}^{[m-1]}) }
\right)
} \nonumber \\
&=
\frac{
\displaystyle\sum_{i=1}^{n} r_{\sigma_i}^{[m-1]} \hat{h}^{[m]}_{j^\ast,\sigma}(x_{ij^\ast})
}{
\displaystyle 2\sum_{i=1}^{n} (\hat{h}^{[m]}_{j^\ast,\sigma}(x_{ij^\ast}))^2 (r_{\sigma_i}^{[m-1]} + 1)
}. \label{eqn:gaussian_aasl_sigma}
\end{align}
Again when $h^{[m]}_{j^\ast,\sigma}(x_{ij^\ast})$ is composed of unpenalized linear base learners, we can write
\[
r_{\sigma_i}^{[m-1]} = \hat{h}^{[m]}_{j^\ast,\sigma}(x_{ij^\ast}) + \varepsilon_i
\]
with $\sum_{i=1}^n \hat{h}^{[m]}_{j^\ast,\sigma}(x_{ij^\ast}) \varepsilon_i = 0$ and $\sum_{i=1}^n \varepsilon_i = 0$. \Cref{eqn:gaussian_aasl_sigma} can then be further rewritten to
\begin{align*}
\nu_{j^\ast,\sigma}^{*[m]}
&=
\frac{
\displaystyle\sum_{i=1}^{n} r_{\sigma_i}^{[m-1]} \hat{h}^{[m]}_{j^\ast,\sigma}(x_{ij^\ast})
}{
\displaystyle 2\sum_{i=1}^{n} (\hat{h}^{[m]}_{j^\ast,\sigma}(x_{ij^\ast}))^2 (r_{\sigma_i}^{[m-1]} + 1)
}
\\
&=
\frac{ \displaystyle\sum_{i=1}^{n} (\hat{h}^{[m]}_{j^\ast,\sigma}(x_{ij^\ast}))^2 }
{ 2\left(
\displaystyle\sum_{i=1}^{n}(\hat h^{[m]}_{j^\ast,\sigma}(x_{ij^\ast}))^2
+
\displaystyle\sum_{i=1}^{n}(\hat h^{[m]}_{j^\ast,\sigma}(x_{ij^\ast}))^2 \,r_{\sigma_i}^{[m-1]}
\right) }
\\
&=
\frac{1}{2} -
\frac{
\displaystyle\sum_{i=1}^{n}(\hat h^{[m]}_{j^\ast,\sigma}(x_{ij^\ast}))^2 \,r_{\sigma_i}^{[m-1]}
}{
2\left(
\displaystyle\sum_{i=1}^{n}(\hat h^{[m]}_{j^\ast,\sigma}(x_{ij^\ast}))^2
+
\displaystyle\sum_{i=1}^{n}(\hat h^{[m]}_{j^\ast,\sigma}(x_{ij^\ast}))^2 \,r_{\sigma_i}^{[m-1]}
\right)
} \\
&=
\frac{1}{2} -
\frac{
\displaystyle\sum_{i=1}^{n} (\hat h_{j^*,\sigma}^{[m]}(x_{ij^*}))^3
+
\displaystyle\sum_{i=1}^{n} (\hat h_{j^*,\sigma}^{[m]}(x_{ij^*}))^2 \varepsilon_i
}{
2\left(
\displaystyle\sum_{i=1}^{n} (\hat h^{[m]}_{j^*,\sigma}(x_{ij^*}))^{\,2}
+
\displaystyle\sum_{i=1}^{n} (\hat h^{[m]}_{j^*,\sigma}(x_{ij^*}))^{\,3}
+
\displaystyle\sum_{i=1}^{n} (\hat h_{j^*,\sigma}^{[m]}(x_{ij^*}))^2 \varepsilon_i
\right)
}
\end{align*}
Assuming $\hat h^{[m]}_{j^*,\sigma}(x_{ij^*}) \approx h$ as $m\rightarrow\infty$ and using $\sum_{i=1}^{n}\varepsilon_i=0$ yields
\begin{align*}
\nu_{j^*,\sigma}^{*[m]}
&\approx
\frac{1}{2} - \frac{ nh^3+h^2\sum_{i=1}^{n}\varepsilon_i }{ 2\left( nh^2+nh^3+h^2\sum_{i=1}^{n}\varepsilon_i \right)
} \\
&=
\frac12 - \frac{h^3}{2(h^2+h^3)} \\
&=
\frac12 - \frac{h}{2+2h} \\
&\xrightarrow{h\rightarrow 0} \frac{1}{2}.
\end{align*}
Therefore, with the same assumptions in \cite{Zhang2022Adaptive}, we can also show that our proposed adaptive step length for $\sigma$ is approximately $0.5$ asymptotically. The AASL for $\sigma$ is further calculated by multiplying the optimal solution with the shrinkage factor $\lambda=0.1$. 

\section{AASL for AFT Weibull distribution}

Suppose we have
\[
\{\tilde{T}_i,\delta_i\}, \qquad i=1,\dots,n,
\]
where $\tilde{T}_i=\min\{T_i, C_i\}$ is the observed survival time with $T_i$ being the underlying survival time and $C_i$ being the censoring time, and $\delta_i=I(T_i \leq C_i)$ is the event indicator.

We assume the following AFT-Weibull model for the underlying survival time
\begin{align}
\label{eqn:aft_weibull}
\log(T_i) = \mu_i + \sigma_i\varepsilon_i,
\end{align}
where
\[
\varepsilon_i \sim \text{Standard Gumbel (minimum)}
\]
with
$f_\varepsilon(\varepsilon_i) = \exp\!\left(\varepsilon_i-\exp(\varepsilon_i)\right)$ and $S_\varepsilon(\varepsilon_i) = \exp\!\left(-\exp(\varepsilon_i)\right)$.

Let's consider a distributional regression approach for the above AFT-Weibull model:
\[
\mu_i = \eta_{\mu_i} \text{ and } \log(\sigma_i) = \eta_{\sigma_i}.
\]
Let's further assume independent censoring, then the loss which is the negative log-likelihood is given as
\begin{align*}
\rho(y_i,\delta_i,\boldsymbol{\eta}_i)
&= -\log\left[\left(\frac{1}{\sigma_i}f_{\varepsilon}\left(\frac{y_i-\mu_i}{\sigma_i}\right)\right)^{\delta_i}\cdot\left(S_{\varepsilon}\left(\frac{y_i-\mu_i}{\sigma_i}\right)\right)^{1-\delta_i}\right] \\
&= \delta_i\log(\sigma_i) - \delta_i\log\!\left(f_\varepsilon(\frac{y_i-\mu_i}{\sigma_i})\right) - (1-\delta_i)\log\!\left(S_\varepsilon(\frac{y_i-\mu_i}{\sigma_i})\right) \\
&= \delta_i\eta_{\sigma_i} -\delta_i\left[ \frac{y_i-\eta_{\mu_i}}{\exp(\eta_{\sigma_i})}-\exp\!\left(\frac{y_i-\eta_{\mu_i}}{\exp(\eta_{\sigma_i})}\right)\right]
-(1-\delta_i)\left[-\exp\!\left( \frac{y_i-\eta_{\mu_i}}{\exp(\eta_{\sigma_i})} \right)\right]\\
&= \delta_i\eta_{\sigma_i} - \delta_i\left( \frac{y_i-\eta_{\mu_i}}{\exp(\eta_{\sigma_i})} \right)
+ \exp\!\left( \frac{y_i-\eta_{\mu_i}}{\exp(\eta_{\sigma_i})} \right),
\end{align*}
where $y_i = \log(\tilde{T}_i)$ and $\boldsymbol{\eta}_i = (\eta_{\mu_i}, \eta_{\sigma_i})^\top$.

The residuals are calculated as negative gradients of loss functions
\begin{align}
r_{\mu_i}
&= -\frac{\partial \rho(y_i,\delta_i, \boldsymbol{\eta}_i)}{\partial \eta_{\mu_i}}
= \exp(-\eta_{\sigma_i})\left( \exp\left(\frac{y_i-\eta_{\mu_i}}{\exp(\eta_{\sigma_i})}\right) - \delta_i \right) , \label{eqn:aft_weibull_residuals_mu}
\\[1ex]
r_{\sigma_i}
&= -\frac{\partial \rho(y_i,\delta_i,\boldsymbol{\eta}_i)}{\partial \eta_{\sigma_i}} \nonumber \\
&= \frac{y_i-\eta_{\mu_i}}{\exp(\eta_{\sigma_i})}\left( \exp\left(\frac{y_i-\eta_{\mu_i}}{\exp(\eta_{\sigma_i})}\right) - \delta_i \right) - \delta_i. \label{eqn:aft_weibull_residuals_sigma}
\end{align}

\subsection{AASL for $\mu$}

According to the general formula in \Cref{eqn:aasl_general}, the asymptotic optimal solution for $\mu$ can be obtained as
\begin{align*}
\nu_{j^\ast,\mu}^{*[m]}
= -
\frac{
\displaystyle
\sum_{i=1}^{n}
r_{\mu_i}^{[m-1]}
\hat h^{[m]}_{j^\ast,\mu}(x_{ij^\ast})
}{
\displaystyle
\sum_{i=1}^{n}
(\hat h^{[m]}_{j^\ast,\mu}(x_{ij^\ast}))^2
\cdot
\left.
\frac{\partial r_{\mu_i}}
{\partial \eta_{\mu_i}}
\right|_{\eta_{\mu_i}=\hat\eta_{\mu_i}^{[m-1]}, \eta_{\sigma_i}=\hat\eta_{\sigma_i}^{[m-1]}}
}
\end{align*}
From \Cref{eqn:aft_weibull_residuals_mu}, we have
\[
\frac{\partial r_{\mu_i}}{\partial \eta_{\mu_i}} =
 - \exp(-2\eta_{\sigma_i})\exp\left(\frac{y_i-\eta_{\mu_i}}{\exp(\eta_{\sigma_i})}\right).
\]
Therefore, we have the asymptotic optimal solution for $\mu$ as
\begin{align}
\nu_{j^\ast,\mu}^{*[m]}
&= -
\frac{
\displaystyle
\sum_{i=1}^{n}
r_{\mu_i}^{[m-1]}
\hat h^{[m]}_{j^\ast,\mu}(x_{ij^\ast})
}{
\displaystyle
\sum_{i=1}^{n}
(\hat h^{[m]}_{j^\ast,\mu}(x_{ij^\ast}))^2
\cdot
\left.
\frac{\partial r_{\mu_i}}
{\partial \eta_{\mu_i}}
\right|_{\eta_{\mu_i}=\hat\eta_{\mu_i}^{[m-1]}, \eta_{\sigma_i}=\hat\eta_{\sigma_i}^{[m-1]}}
} \nonumber \\
&= 
\frac{
\displaystyle
\sum_{i=1}^{n}
r_{\mu_i}^{[m-1]}
\hat h^{[m]}_{j^\ast,\mu}(x_{ij^\ast})
}{
\displaystyle
\sum_{i=1}^{n}
(\hat h^{[m]}_{j^\ast,\mu}(x_{ij^\ast}))^2
\exp(-2\hat\eta_{\sigma_i}^{[m-1]})\exp\left(\frac{y_i-\hat\eta_{\mu_i}^{[m-1]}}{\exp(\hat\eta_{\sigma_i}^{[m-1]})}\right)
}.
\end{align}
The AASL for $\mu$ is further calculated by multiplying the asymptotic optimal solution with the shrinkage factor $\lambda=0.1$. 

\subsection{AASL for $\sigma$}
According to the general formula in \Cref{eqn:aasl_general}, the asymptotic analytical solution for $\sigma$ is calculated as:
\begin{align*}
\nu_{j^\ast,\sigma}^{*[m]}
= -
\frac{
\displaystyle
\sum_{i=1}^{n}
r_{\sigma_i}^{[m-1]}
\hat h^{[m]}_{j^\ast,\sigma}(x_{ij^\ast})
}{
\displaystyle
\sum_{i=1}^{n}
(\hat h^{[m]}_{j^\ast,\sigma}(x_{ij^\ast}))^2
\cdot
\left.
\frac{\partial r_{\sigma_i}}
{\partial \eta_{\sigma_i}}
\right|_{\eta_{\mu_i}=\hat\eta_{\mu_i}^{[m-1]}, \eta_{\sigma_i}=\hat\eta_{\sigma_i}^{[m-1]}}
}
\end{align*}
From \Cref{eqn:aft_weibull_residuals_sigma}, we have
\begin{align*}
\frac{\partial r_{\sigma_i}}{\partial \eta_{\sigma_i}}
&= - (y_i-\eta_{\mu_i}) \exp(-\eta_{\sigma_i}) \left(\exp\left(\frac{y_i-\eta_{\mu_i}}{\exp(\eta_{\sigma_i})}\right) - \delta_i \right) \\
&\quad - (y_i-\eta_{\mu_i})^2 \exp(-2\eta_{\sigma_i})\exp\left(\frac{y_i-\eta_{\mu_i}}{\exp(\eta_{\sigma_i})}\right) \\
&= -(r_{\sigma_i}+\delta_i) - (y_i-\eta_{\mu_i})^2 \exp(-2\eta_{\sigma_i})\exp\left(\frac{y_i-\eta_{\mu_i}}{\exp(\eta_{\sigma_i})}\right).
\end{align*}
Therefore, we have the asymptotic optimal solution for $\sigma$ as
\begin{align}
\nu_{j^\ast,\sigma}^{*[m]}
&= -
\frac{
\displaystyle
\sum_{i=1}^{n}
r_{\sigma_i}^{[m-1]}
\hat h^{[m]}_{j^\ast,\sigma}(x_{ij^\ast})
}{
\displaystyle
\sum_{i=1}^{n}
(\hat h^{[m]}_{j^\ast,\sigma}(x_{ij^\ast}))^2
\cdot
\left.
\frac{\partial r_{\sigma_i}}
{\partial \eta_{\sigma_i}}
\right|_{\eta_{\mu_i}=\hat\eta_{\mu_i}^{[m-1]}, \eta_{\sigma_i}=\hat\eta_{\sigma_i}^{[m-1]}}
} \nonumber \\
&= 
\frac{
\displaystyle
\sum_{i=1}^{n}
r_{\sigma_i}^{[m-1]}
\hat h^{[m]}_{j^\ast,\sigma}(x_{ij^\ast})
}{
\displaystyle
\sum_{i=1}^{n}
(\hat h^{[m]}_{j^\ast,\sigma}(x_{ij^\ast}))^2
\left[ r_{\sigma_i}^{[m-1]} + \delta_i + (y_i-\hat\eta_{\mu_i}^{[m-1]})^2 \exp(-2\hat\eta_{\sigma_i}^{[m-1]})\exp\left(\frac{y_i-\hat\eta_{\mu_i}^{[m-1]}}{\exp(\hat\eta_{\sigma_i}^{[m-1]})}\right) \right]
}.
\end{align}
The AASL for $\sigma$ is further calculated by multiplying the asymptotic optimal solution with the shrinkage factor $\lambda=0.1$. 

\section{AASL for negative binomial distribution}

For a negative binomial distribution, suppose we have
\[
Y_i \sim  \mathcal{NB}(\mu_i, \alpha_i), \ i=1,\dots, n
\]
with
\[
\mathbb{E}[Y_i] = \mu_i,
\qquad
\operatorname{Var}(Y_i) = \mu_i + \alpha_i\mu_i^2.
\]
The probability mass function is then
\[
\Pr(Y_i=y_i\mid\mu_i,\alpha_i)
=
\frac{
\Gamma\!\left(y_i+\frac1{\alpha_i}\right)
}{
\Gamma(y_i+1) \Gamma\!\left(\frac1{\alpha_i}\right)
}
\left( \frac{1/\alpha_i}{\mu_i+1/\alpha_i} \right)^{1/\alpha_i}
\left( \frac{\mu_i}{\mu_i+1/\alpha_i} \right)^{y_i}.
\]
Consider the distribution regression model with log-link function
\[
\log(\mu_i)=\eta_{\mu_i},
\qquad
\log(\alpha_i)=\eta_{\alpha_i}.
\]
The loss which is the negative log-likelihood is then given as
\begin{align*}
\rho(y_i, \boldsymbol{\eta}_i))
&=
-\log \Pr(Y_i=y_i \mid \eta_{\mu_i}, \eta_{\alpha_i})  \\
&=
-\Bigg[
\log\Gamma\!\left( y_i+\exp(-\eta_{\alpha_i}) \right)
- \log\Gamma(y_i+1)
- \log\Gamma\!\left( \exp(-\eta_{\alpha_i}) \right) \\
&\qquad
+ \exp(-\eta_{\alpha_i}) \log\left(
\frac{ \exp(-\eta_{\alpha_i}) }{ \exp(\eta_{\mu_i}) + \exp(-\eta_{\alpha_i}) }
\right)
+ y_i \log\left(
\frac{ \exp(\eta_{\mu_i}) }{ \exp(\eta_{\mu_i}) + \exp(-\eta_{\alpha_i}) }
\right)
\Bigg].
\end{align*}
The residuals are calculated as negative gradients of the loss function
\begin{align}
r_{\mu_i}
&=
- \frac{\partial \rho(y_i,\boldsymbol{\eta}_i)}{\partial \eta_{\mu_i}}
= \left(y_i-\exp(\eta_{\mu_i})\right) \frac{ \exp(-\eta_{\alpha_i}) }{ \exp(\eta_{\mu_i})+\exp(-\eta_{\alpha_i}) }, \label{eqn:nb_residuals_mu}
\\[1ex]
r_{\alpha_i}
&=
-\frac{\partial \rho(y_i,\boldsymbol{\eta}_i)}{\partial \eta_{\alpha_i}} \nonumber \\
&= -\exp(-\eta_{\alpha_i}) \Big[
\psi\!\left(y_i+\exp(-\eta_{\alpha_i})\right) - \psi\!\left(\exp(-\eta_{\alpha_i})\right)
\Big]  \nonumber \\
&\quad
+ \exp(-\eta_{\alpha_i})\log\left( \frac{ \exp(\eta_{\mu_i}) + \exp(-\eta_{\alpha_i}) }{ \exp(-\eta_{\alpha_i}) } \right)
+ \left( y_i-\exp(\eta_{\mu_i}) \right)\frac{ \exp(-\eta_{\alpha_i}) }{ \exp(\eta_{\mu_i}) +
\exp(-\eta_{\alpha_i}) }, \label{eqn:nb_residuals_alpha}
\end{align}
where $\psi(\cdot)$ denotes the digamma function.

\subsection{AASL for $\mu$}

According to the general formula in \Cref{eqn:aasl_general}, the asymptotic optimal solution for $\mu$ can be obtained as
\begin{align*}
\nu_{j^\ast,\mu}^{*[m]}
=
-\frac{
\displaystyle
\sum_{i=1}^{n}
r_{\mu_i}^{[m-1]}
\hat h^{[m]}_{j^\ast,\mu}(x_{ij^\ast})
}{
\displaystyle
\sum_{i=1}^{n}
(\hat h^{[m]}_{j^\ast,\mu}(x_{ij^\ast}))^2
\cdot
\left.
\frac{\partial r_{\mu_i}}
{\partial \eta_{\mu_i}}
\right|_{\eta_{\mu_i}=\hat\eta_{\mu_i}^{[m-1]}, \eta_{\alpha_i}=\hat\eta_{\alpha_i}^{[m-1]}}
}
\end{align*}
From \Cref{eqn:nb_residuals_mu}, we have
\[
\frac{\partial r_{\mu_i}}{\partial \eta_{\mu_i}} =
 -\left( \exp(-\eta_{\alpha_i})+y_i \right)
\left(\frac{ \exp(\eta_{\mu_i}) }{ \exp(\eta_{\mu_i})+\exp(-\eta_{\alpha_i}) }\right)
\left(\frac{ \exp(-\eta_{\alpha_i}) }{ \exp(\eta_{\mu_i})+\exp(-\eta_{\alpha_i}) }\right).
\]
For boosting step $m$, define
\begin{align}
\label{eqn:nb_prob}
\hat{p}_i^{[m]} = \frac{ \exp(-\hat\eta_{\alpha_i}^{[m]}) }{ \exp(\hat\eta_{\mu_i}^{[m]})+\exp(-\hat\eta_{\alpha_i}^{[m]})} .
\end{align}
Therefore, we have the asymptotic optimal solution for $\mu$ as
\begin{align}
\label{eqn:nb_aasl_mu}
\nu_{j^\ast,\mu}^{*[m]}
= \frac{
\displaystyle
\sum_{i=1}^{n}
r_{\mu_i}^{[m-1]}
\hat h^{[m]}_{j^\ast,\mu}(x_{ij^\ast})
}{
\displaystyle\sum_{i=1}^{n}
(\hat h^{[m]}_{j^\ast,\mu}(x_{ij^*}))^{\,2}
\left( \exp(-\hat\eta_{\alpha_i}^{[m-1]})+y_i \right) \hat{p}_i^{[m-1]} (1-\hat{p}_i^{[m-1]})
}.
\end{align}
The AASL for $\mu$ is further calculated by multiplying the asymptotic optimal solution with the shrinkage factor $\lambda=0.1$. 

\subsection{AASL for $\alpha$}

According to the general formula in \Cref{eqn:aasl_general}, the asymptotic optimal solution for $\alpha$ can be obtained as
\begin{align}
\label{eqn:nb_aasl_alpha}
\nu_{j^\ast,\alpha}^{*[m]}
= -\frac{
\displaystyle
\sum_{i=1}^{n}
r_{\alpha_i}^{[m-1]}
\hat h^{[m]}_{j^\ast,\alpha}(x_{ij^\ast})
}{
\displaystyle
\sum_{i=1}^{n}
(\hat h^{[m]}_{j^\ast,\alpha}(x_{ij^\ast}))^2
\cdot
\left.
\frac{\partial r_{\alpha_i}}
{\partial \eta_{\alpha_i}}
\right|_{\eta_{\alpha_i}=\hat\eta_{\alpha_i}^{[m-1]}, \eta_{\mu_i}=\hat\eta_{\mu_i}^{[m-1]}}
}
\end{align}

From \Cref{eqn:nb_residuals_alpha}, we have
\begin{align*}
\frac{\partial r_{\alpha_i}}{\partial \eta_{\alpha_i}} &=
 -r_{\alpha_i} + \exp(-2\eta_{\alpha_i})\left[
\psi_1\!\left(y_i+\exp(-\eta_{\alpha_i})\right) - \psi_1\!\left(\exp(-\eta_{\alpha_i})\right)
\right] \\
&\quad + \exp(-\eta_{\alpha_i})\left( \frac{ \exp(\eta_{\mu_i}) }{ \exp(\eta_{\mu_i})+\exp(-\eta_{\alpha_i}) }  \right)^2
+ y_i \left( \frac{ \exp(-\eta_{\alpha_i}) }{ \exp(\eta_{\mu_i})+\exp(-\eta_{\alpha_i}) }  \right)^2,
\end{align*}
where $\psi_1(\cdot)$ denotes the tri-gamma function.

With definition in \Cref{eqn:nb_prob}, we have
\begin{align*}
&\left.\frac{\partial r_{\alpha_i}}{\partial \eta_{\alpha_i}}\right|_{\eta_{\alpha_i}=\hat\eta_{\alpha_i}^{[m-1]}, \eta_{\mu_i}=\hat\eta_{\mu_i}^{[m-1]}}
= \\
& \quad -r_{\alpha_i}^{[m-1]} 
+ \exp(-2\hat\eta_{\alpha_i}^{[m-1]})\left[
\psi_1\!\left(y_i+\exp(-\hat\eta_{\alpha_i}^{[m-1]})\right) - \psi_1\!\left(\exp(-\hat\eta_{\alpha_i}^{[m-1]})\right)
\right] \\
&\quad + \exp(-\hat\eta_{\alpha_i}^{[m-1]}) (1-\hat{p}_i^{[m-1]})^2
+ y_i (\hat{p}_i^{[m-1]})^2.    
\end{align*}
Plugging this into \Cref{eqn:nb_aasl_alpha} gives the $\nu_{j^\ast,\alpha}^{*[m]}$. Further multiplying by the shrinkage factor $\lambda=0.1$ will give us the AASL for $\alpha$ of the negative binomial distribution.

\section{Additional simulation results}

\subsection{Gaussian}

\begin{figure}[!h]
\centering
\includegraphics[width=\textwidth]{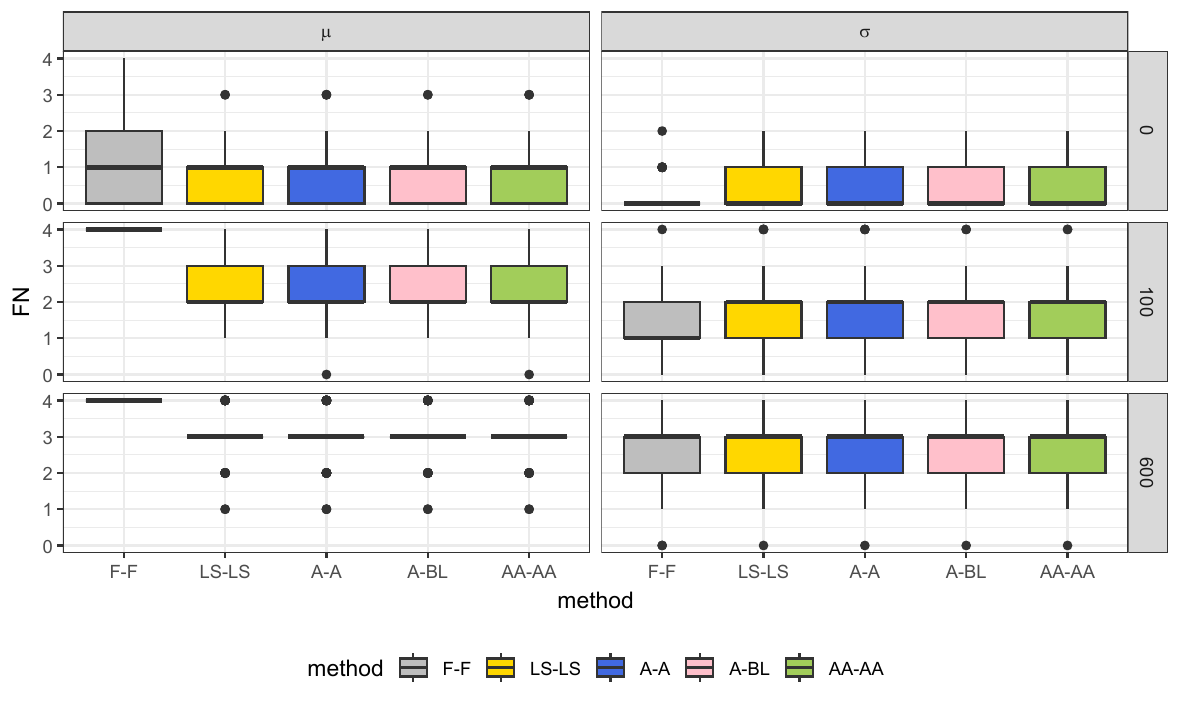}
\caption{Distribution of the number of false negatives from 100 simulation runs in the Gaussian simulation setting for different number of additional non-informative covariates (rows). }
\label{fig:gaus_fn}
\end{figure}

\begin{figure}[!h]
\centering
\includegraphics[width=\textwidth]{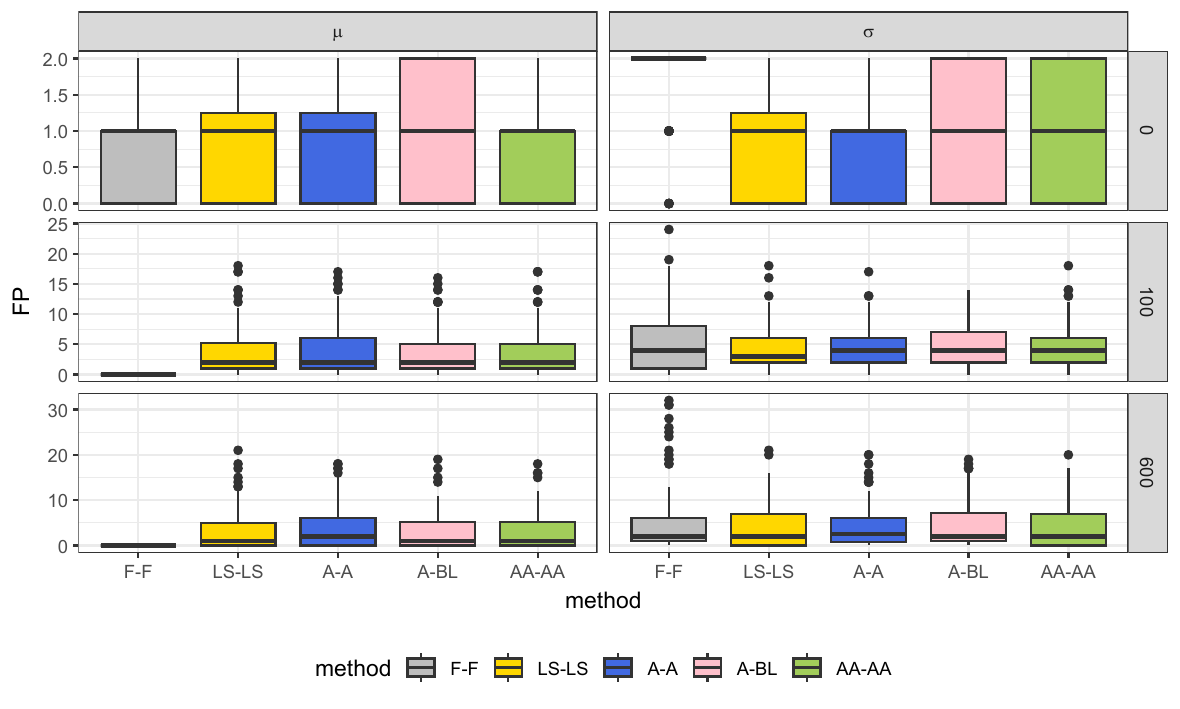}
\caption{Distribution of the number of false positives from 100 simulation runs in the Gaussian simulation setting for different number of additional non-informative covariates (rows). }
\label{fig:gaus_fp}
\end{figure}

\clearpage

\subsection{AFT Weibull}

\begin{figure}[!h]
\centering
\includegraphics[width=\textwidth]{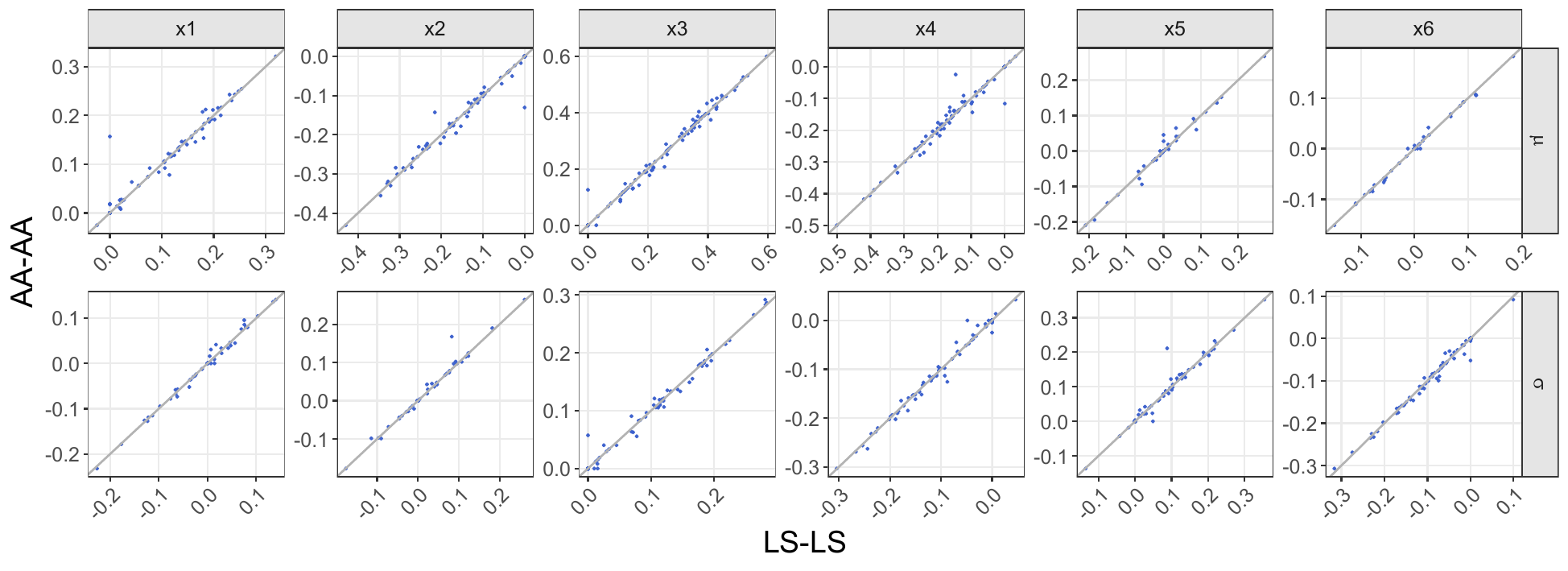}
\caption{Direct comparison of the coefficient estimates by AA-AA and LS-LS for the 100 simulation runs without additional non-informative covariates in the AFT Weibull simulation setting .}
\label{fig:aftwb_coef_AAvsLS}
\end{figure}

\begin{figure}[!h]
\centering
\includegraphics[width=\textwidth]{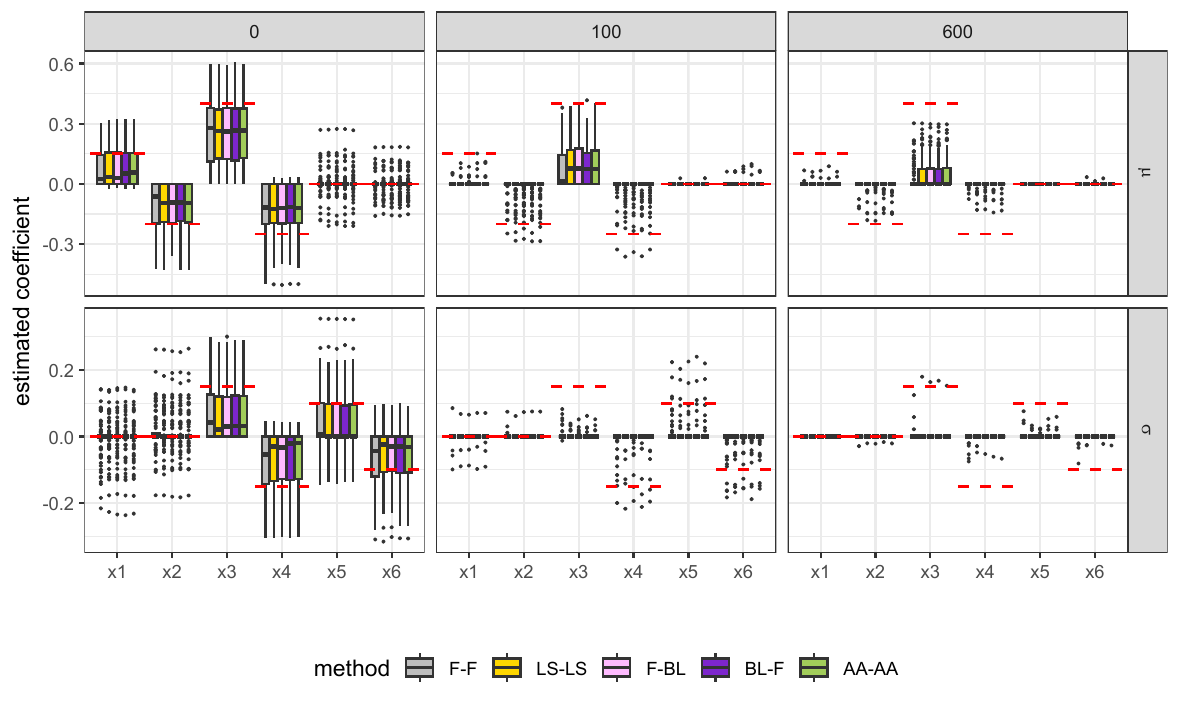}
\caption{Distribution of the coefficient estimates from 100 simulation runs in the AFT Weibull simulation setting for different number of additional non-informative covariates (columns). The red dashed lines represent the true coefficients.}
\label{fig:aftwb_coef}
\end{figure}

\begin{figure}[!h]
\centering
\includegraphics[width=\textwidth]{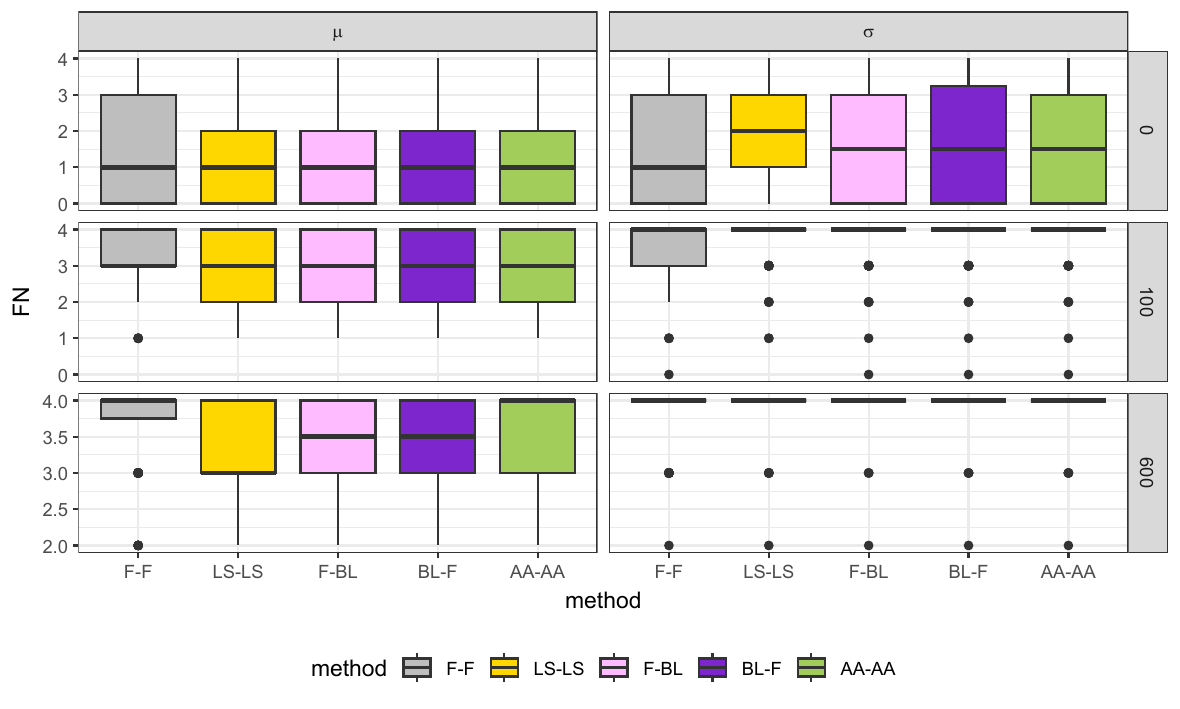}
\caption{Distribution of the number of false negatives from 100 simulation runs in the AFT Weibull simulation setting for different number of additional non-informative covariates (rows). }
\label{fig:aftwb_fn}
\end{figure}

\begin{figure}[!h]
\centering
\includegraphics[width=\textwidth]{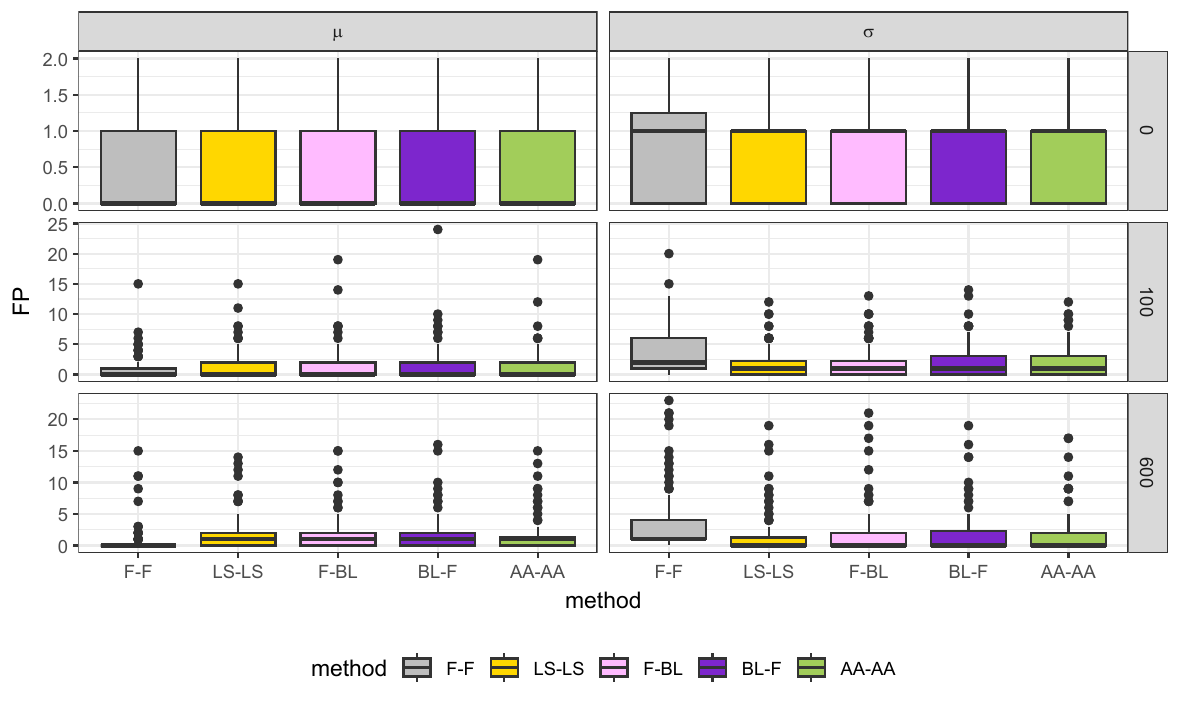}
\caption{Distribution of the number of false positives from 100 simulation runs in the AFT Weibull simulation setting for different number of additional non-informative covariates (rows). }
\label{fig:aftwb_fp}
\end{figure}

\begin{figure}[!h]
\centering
\includegraphics[width=\textwidth]{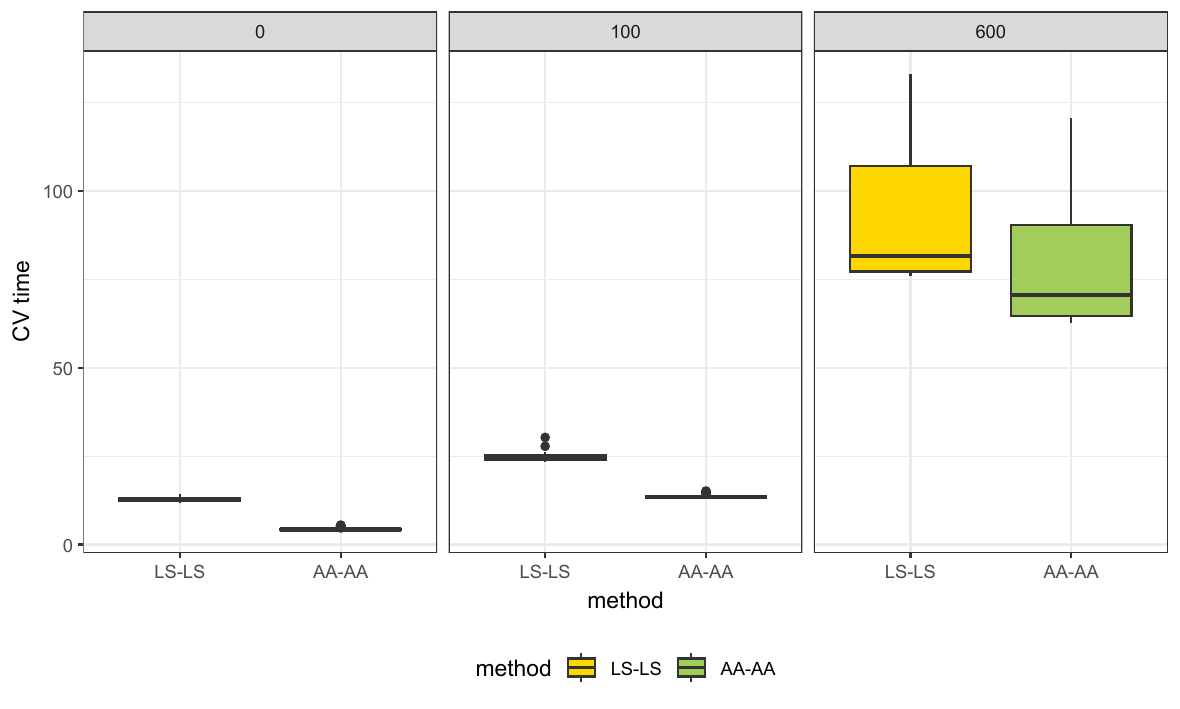}
\caption{Distribution of running time for 10-fold cross validations from 100 simulation runs under the AFT Weibull simulation setting for different number of additional non-informative covariates (columns). The running time measures how many minutes it takes to run the cross validation on a computer with 4-core CPU and 16G memory.}
\label{fig:aftwb_time}
\end{figure}

\clearpage

\subsection{Negative binomial}

\begin{figure}[!h]
\centering
\includegraphics[width=\textwidth]{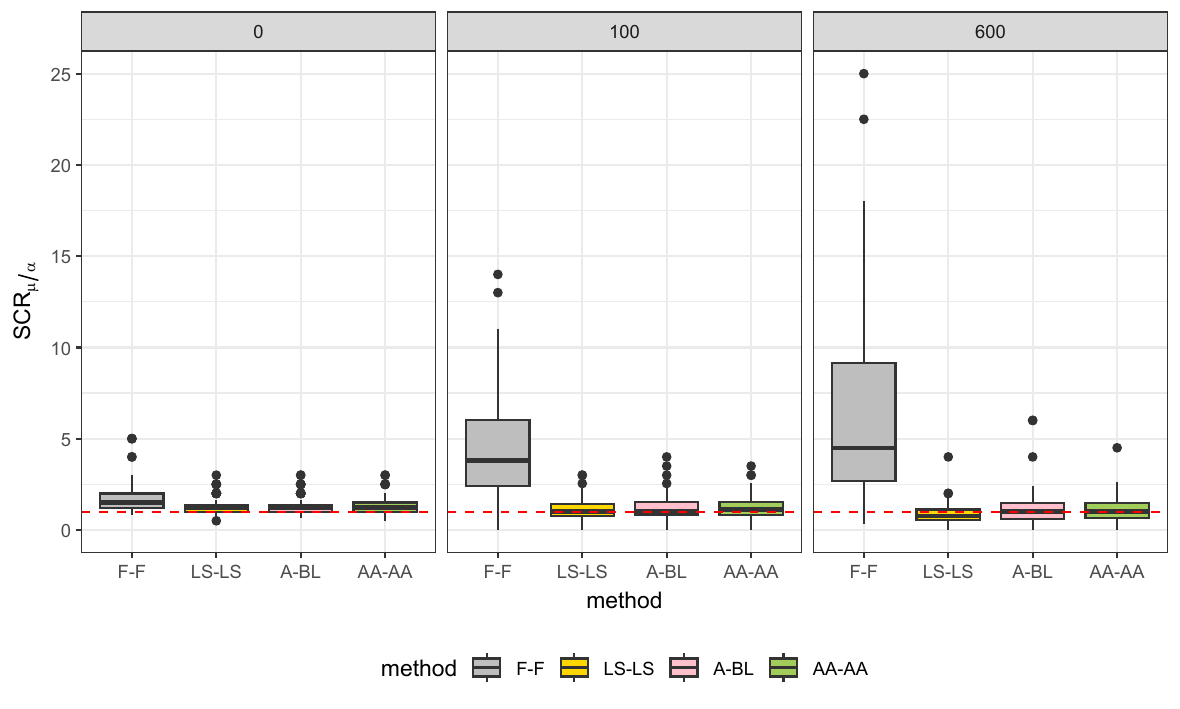}
\caption{Distribution of the ratio of numbers of selected covariates for $\mu$ relative to $\alpha$ ($\text{SCR}_{\mu/\alpha}$) under the negative binomial simulation setting for different number of additional non-informative covariates (columns). The dashed line indicates the benchmark SCR of 1. }
\label{fig:nb_scr}
\end{figure}

\begin{figure}[!h]
\centering
\includegraphics[width=\textwidth]{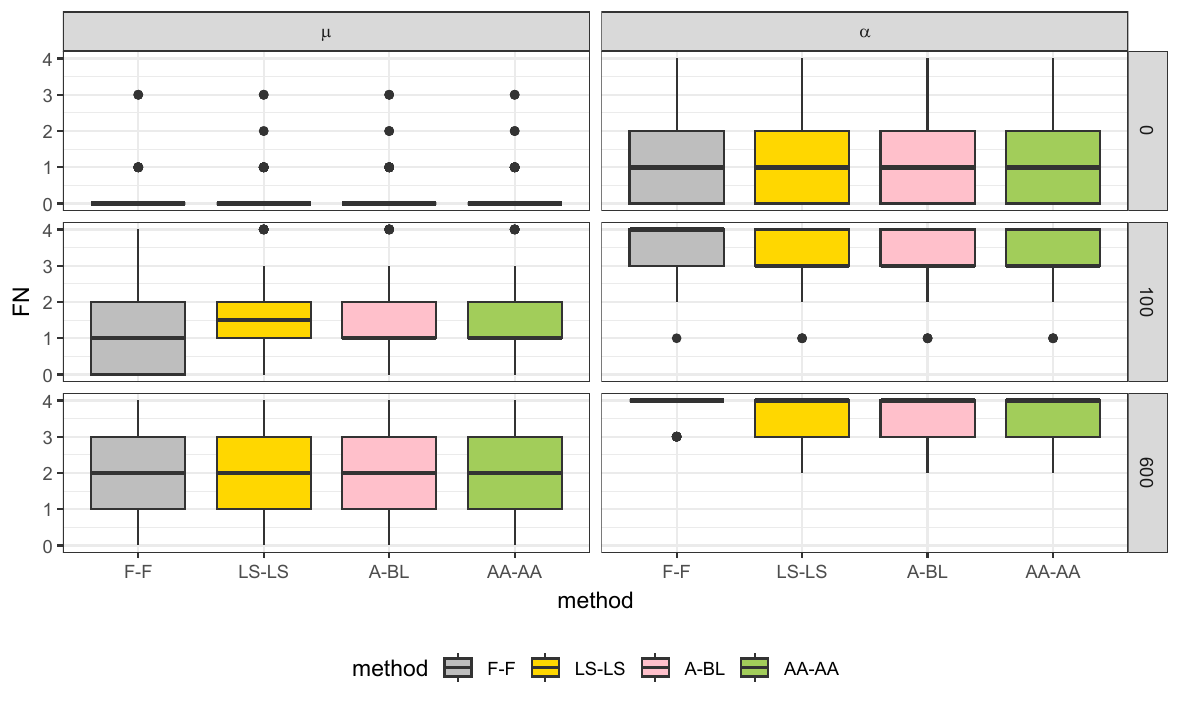}
\caption{Distribution of the number of false negatives from 100 simulation runs in the negative binomial simulation setting for different number of additional non-informative covariates (rows). }
\label{fig:nb_fn}
\end{figure}

\begin{figure}[!h]
\centering
\includegraphics[width=\textwidth]{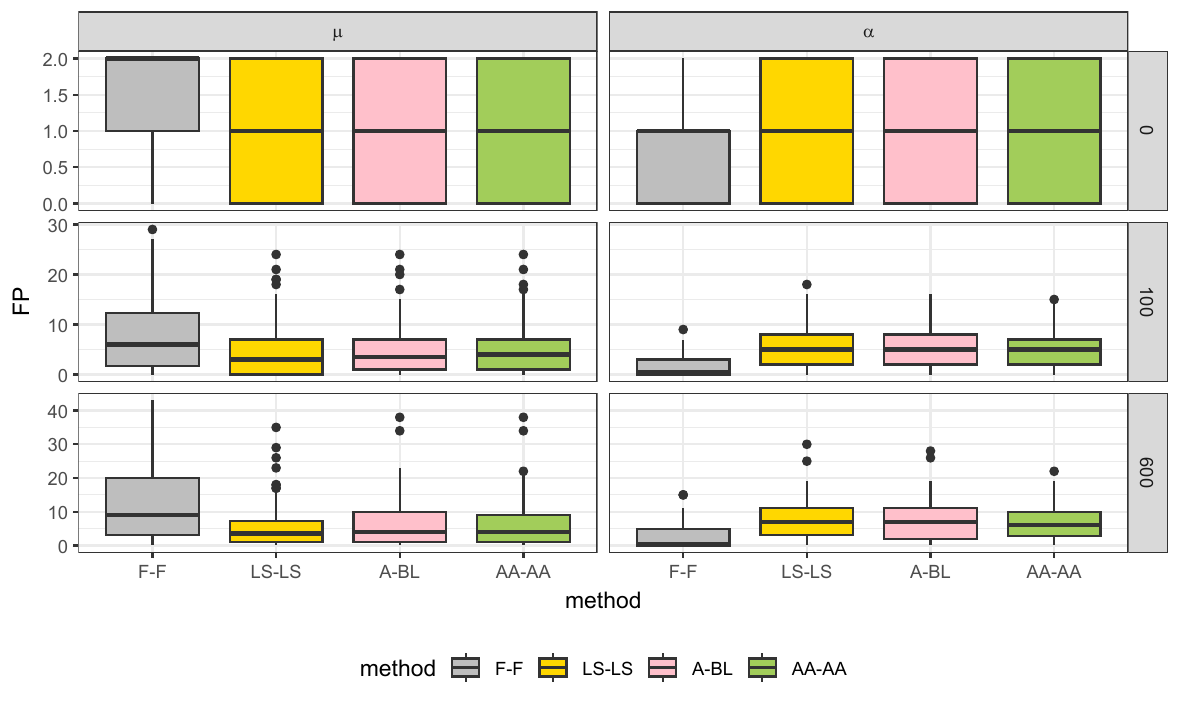}
\caption{Distribution of the number of false positives from 100 simulation runs in the negative binomial simulation setting for different number of additional non-informative covariates (rows). }
\label{fig:nb_fp}
\end{figure}

\begin{figure}[!h]
\centering
\includegraphics[width=\textwidth]{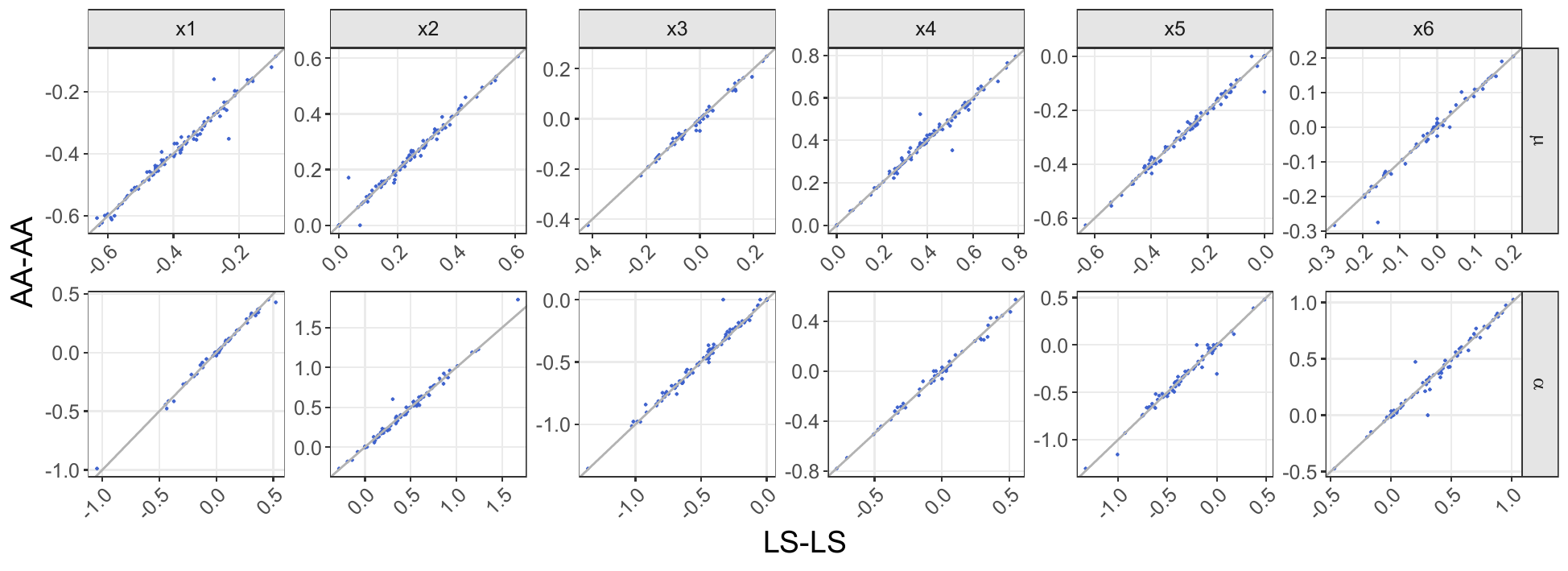}
\caption{Direct comparison of the coefficient estimates by AA-AA and LS-LS for the 100 simulation runs without additional non-informative covariates in the negative binomial simulation setting.}
\label{fig:nb_coef_AAvsLS}
\end{figure}

\begin{figure}[!h]
\centering
\includegraphics[width=\textwidth]{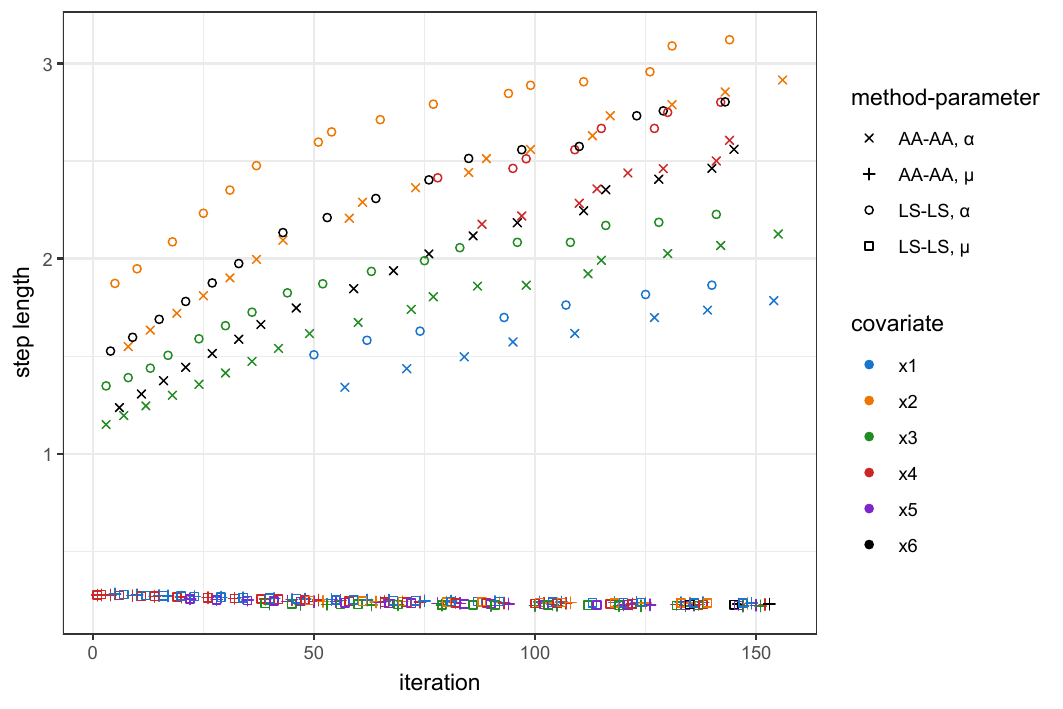}
\caption{Direct comparison of the step lengths obtained by AA-AA and LS-LS for a random simulation run in the negative binomial simulation setting without additional non-informative covariates.}
\label{fig:nb_sl_AAvsLS}
\end{figure}

\begin{figure}[!h]
\centering
\includegraphics[width=\textwidth]{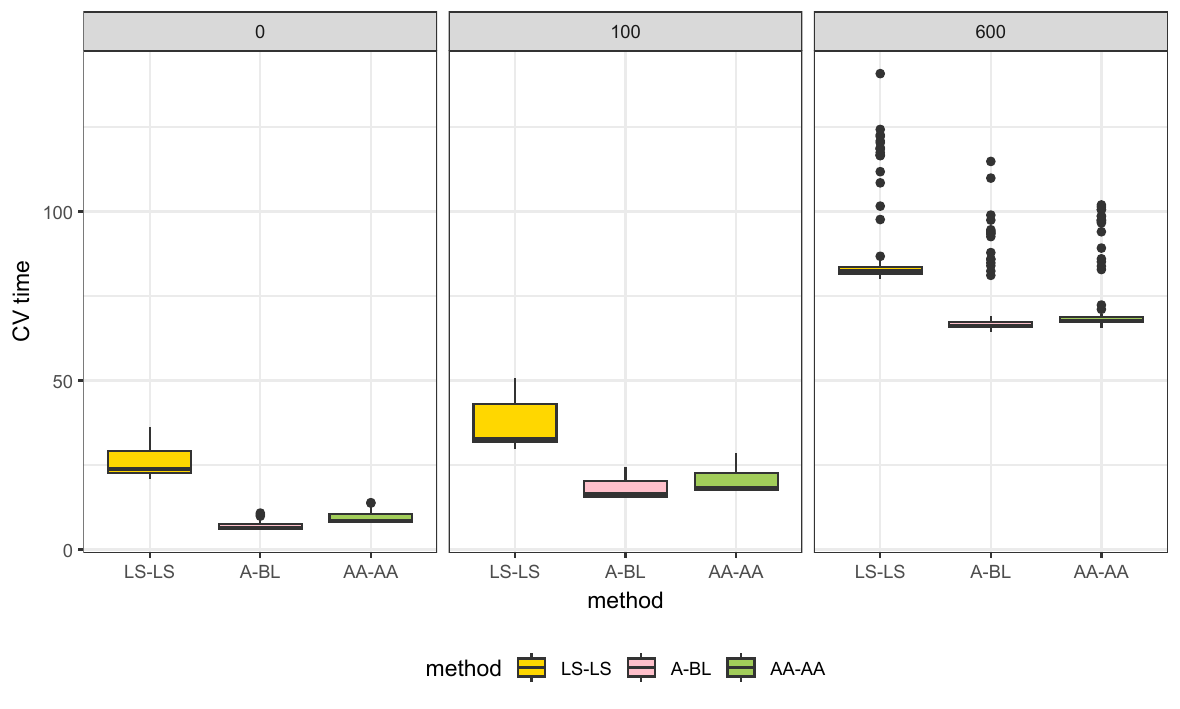}
\caption{Distribution of running time for 10-fold cross-validations from 100 simulation runs under the negative binomial simulation setting for different number of additional non-informative covariates (columns). The running time measures how many minutes it takes to run the cross-validation on a computer with 4-core CPU and 16G memory.}
\label{fig:nb_time}
\end{figure}

\clearpage

\section{Additional information on real data applications}

\subsection{Survival time for diffuse large-B-cell lymphoma patients}

\begin{table}[ht]
\label{aftwb_rd_summarystat}
\centering
\caption{Summary statistics by IPI categorization. Observed survival time is measured in years.}
\begin{tabular}{lccc}
\hline
\textbf{IPI} & \textbf{n} & \textbf{event proportion} & \textbf{mean (SD) of observed survival time} \\ \hline
high         & 32                   & 84.38\%                   & 2.19 (2.90)                                  \\
medium       & 108                  & 66.67\%                   & 3.93 (4.35)                                  \\
low          & 82                   & 34.15\%                   & 5.84 (4.32)                                  \\ \hline
total        & 222                  & 57.21\%                   & 4.38 (4.33)                                  \\ \bottomrule
\end{tabular}
\end{table}

\newpage

\subsection{Number of doctor's visits in Australia}

\begin{table}[ht]
\centering
\caption{Overview of the variables in the Australian health care data. For more detailed description of the data, see \cite{cameron1988microeconometric}.}
\label{tab:doctor_data}
\begin{tabular}{lp{11cm}}
\toprule
\textbf{Variable} & \textbf{Description} \\
\midrule
\textbf{doctorco} & Number of consultations with a doctor or specialist in the past 2 weeks.                                                                   \\
\textbf{age}      & Age in years.                                                                                                                              \\
\textbf{sex}      & 1 if female, 0 if male.                                                                                                                    \\
\textbf{income}   & Monthly income in Australian dollars.                                                                                                      \\
\textbf{levyplus} & 1 if covered by private health insurance fund for private patient in public hospital (with doctor of choice), 0 otherwise.                 \\
\textbf{freepoor} & 1 if covered free by government because low income, recent immigrant, unemployed, 0 otherwise.                                             \\
\textbf{freepera} & 1 if covered free by government because of old age, disability pension, invalid veteran or family of deceased veteran, 0 otherwise.        \\
\textbf{illness}  & Number of illnesses in the past 2 weeks, 0 to 5 or more.                                                                                   \\
\textbf{actdays}  & Number of days of reduced activity in the past two weeks due to illness or injury.                                                         \\
\textbf{hscore}   & General health questionnaire score using Goldberg’s method. High score indicates bad health.                                               \\
\textbf{chcond1}  & 1 if chronic condition(s) but not limited in activity, 0 otherwise.                                                                        \\
\textbf{chcond2}  & 1 if chronic condition(s) and limited in activity, 0 otherwise.                                                                            \\
\textbf{nondocco} & Number of consultations with non-doctor health professionals in the past 4 weeks.                                                          \\
\textbf{hospadmi} & Number of admissions to a hospital, psychiatric hospital, nursing or convalescent home in the past 12 months (up to 5 or more admissions). \\
\textbf{hospdays} & Number of nights in a hospital, etc. during most recent admission, 0 if no admission in the past 12 months.                                \\
\textbf{medicine} & Total number of prescribed and non-prescribed medications used in past 2 days.                                                             \\
\textbf{prescrib} & Total number of prescribed medications used in past 2 days.                                                                                \\ \hline
\bottomrule
\end{tabular}
\end{table}

\begin{table}[ht]
\centering
\caption{Summary statistics for the $n=5190$ observations in the Australian health care data.}
\begin{tabularx}{\textwidth}{YY}
\toprule
\textbf{Variable}    & \textbf{Summary statistics} \\ \hline
sex = female (\%)    & 2702 (52.1)                 \\
age (mean (SD))      & 40.64 (20.48)               \\
income (mean (SD))   & 583.16 (368.91)             \\
levyplus = 1 (\%)    & 2298 (44.3)                 \\
freepoor = 1 (\%)    & 222 (4.3)                   \\
freepera = 1 (\%)    & 1091 (21.0)                 \\
illness (mean (SD))  & 1.43 (1.38)                 \\
actdays (mean (SD))  & 0.86 (2.89)                 \\
hscore (mean (SD))   & 1.22 (2.12)                 \\
chcond1 = 1 (\%)     & 2092 (40.3)                 \\
chcond2 = 1 (\%)     & 605 (11.7)                  \\
doctorco (mean (SD)) & 0.30 (0.80)                 \\
nondocco (mean (SD)) & 0.21 (0.97)                 \\
hospadmi (mean (SD)) & 0.17 (0.51)                 \\
hospdays (mean (SD)) & 1.33 (6.12)                 \\
medicine (mean (SD)) & 1.22 (1.56)                 \\
prescrib (mean (SD)) & 0.86 (1.42)                 \\ \bottomrule
\end{tabularx}
\end{table}

\newpage

\bibliographystyle{plainnat}
\bibliography{reference}